\documentclass[sigconf]{acmart}
\setcopyright{none}              \renewcommand\footnotetextcopyrightpermission[1]{}                        
\AtBeginDocument{%
  \providecommand\BibTeX{{%
    Bib\TeX}}}
\usepackage{graphicx}
\usepackage{algorithm,algorithmic}
\usepackage{enumitem}
\usepackage{adjustbox}
\usepackage{booktabs}
\usepackage{makecell}
\usepackage{tikzducks}
\usepackage{ifthen}

\newboolean{showcomments}
\setboolean{showcomments}{true}
\def\BibTeX{{\rm B\kern-.05em{\sc i\kern-.025em b}\kern-.08em
    T\kern-.1667em\lower.7ex\hbox{E}\kern-.125emX}}

\makeatletter
\newcommand{\mynote}[3]{%
  \ifthenelse{\boolean{showcomments}}{%
   {\bfseries\sffamily\small#1:}
   {\small$\blacktriangleright$\textsf{\emph{\color{#3}{#2}}}$\blacktriangleleft$}}%
  {%
   \@bsphack
   \@esphack
  }%
}
\makeatother

\definecolor{salmon}{RGB}{250,128,114}

\begin{document}
\setlength{\emergencystretch}{2em}

\newcommand{\M}{ATLAS}
\title{Advancing Agentic Code Generation\\ and Optimization for AMD AI Engines}

\author{Shixin Ji}
\affiliation{%
  \institution{Brown University}
  \city{Providence}
  \state{RI}
  \country{USA}
}
\email{shixin\_ji@brown.edu}
\author{Xingzhen Chen}
\affiliation{%
  \institution{Brown University}
  \city{Providence}
  \state{RI}
  \country{USA}
}
\email{xingzhen_chen@brown.edu}
\author{Ye Yuan}
\affiliation{%
  \institution{Brown University}
  \city{Providence}
  \state{RI}
  \country{USA}
}
\email{ye_yuan1@brown.edu}
\author{Jack Adiletta}
\affiliation{%
  \institution{Brown University}
  \city{Providence}
  \state{RI}
  \country{USA}
}
\email{jack_adiletta@brown.edu}
\author{Zhuoping Yang}
\affiliation{%
  \institution{Brown University}
  \city{Providence}
  \state{RI}
  \country{USA}
}
\email{zhuoping_yang@brown.edu}
\author{Peipei Zhou}
\affiliation{%
  \institution{Brown University}
  \city{Providence}
  \state{RI}
  \country{USA}
}
\email{peipei_zhou@brown.edu}



\begin{abstract}
AMD AI Engines (AIEs) promise low-latency, energy-efficient edge deep neural network inference, yet programming them for high performance requires expertise in both general computer architecture and platform-specific microarchitectural features, such as vector/matrix execution units.
Large language model (LLM)-based agents have successfully generated high-performance CUDA code for GPUs, or Verilog and high-level synthesis (HLS) code for hardware accelerators, but the generation of AIE kernels and graphs remains largely unexplored.
\textbf{From an agentic workflow perspective},
Existing work lacks systematic evaluation of LLM-generated code for functional correctness, performance, and optimization cost, as well as investigation into the effectiveness of incorporating hardware knowledge as reusable skills.
\textbf{From a dataset perspective}, existing AIE code and test cases are fragmented across repositories, with some lacking complete design implementations and others missing corresponding test cases, highlighting the need for a unified, high-quality dataset to support agentic code generation and evaluation.

We therefore propose ATLAS, an agentic toolchain and dataset for AI Engine compilation, optimization, and composition.
The \textbf{ATLAS dataset} contains 180 single-kernel and 34 operator-level design points, covering the essential operators commonly used in deep learning workloads, targeting AIE-ML v1 on VEK280. 
Each design point includes a highly efficient, manually tuned reference design and reusable reference tests for holistic evaluation across current and future AIE architectures.
The \textbf{ATLAS framework} generates single-tile and operator-level AIE programs through an implementation-evaluation-diagnosis loop that embeds hardware knowledge via skills.
We evaluate ATLAS across different backend LLMs, framework configurations, and AIE generations.
ATLAS achieves a 100\% code-generation correctness rate and 8.17$\times$ and 2.21$\times$ higher average performance on single-tile and operator tasks than human-written reference designs.
With skills, average operator performance improves by 15\% on GPT-6 Astra, 49\% on GPT-5.6-Luna, and 83\% on DeepSeek 4.1-Flash, compared with the same models without skills.
To assess the effectiveness of different framework configurations, we conduct sensitivity studies on representative kernels, comparing ATLAS with a vanilla agent workflow and examining the effects of Internet access, reasoning effort, and maximum iteration count, as well as run-to-run consistency.
To demonstrate forward portability to unseen AIE architectures and operation types, we show how the ATLAS dataset and reusable hardware knowledge encapsulated in the ATLAS framework facilitate code generation for AIE-ML v2 on VEK385 and test ATLAS on Polybench kernels.
Beyond kernel- or operator-level optimization, we demonstrate through a case study how ATLAS, with a human expert in the loop, accelerates application-level development on the heterogeneous ACAP platform. 
\vspace{-10pt}
\end{abstract}



\maketitle
\pagestyle{plain}

\section{Introduction}
\label{sec: introduction}

\begin{figure}[t!]
    \centering
    \includegraphics[width=\linewidth]{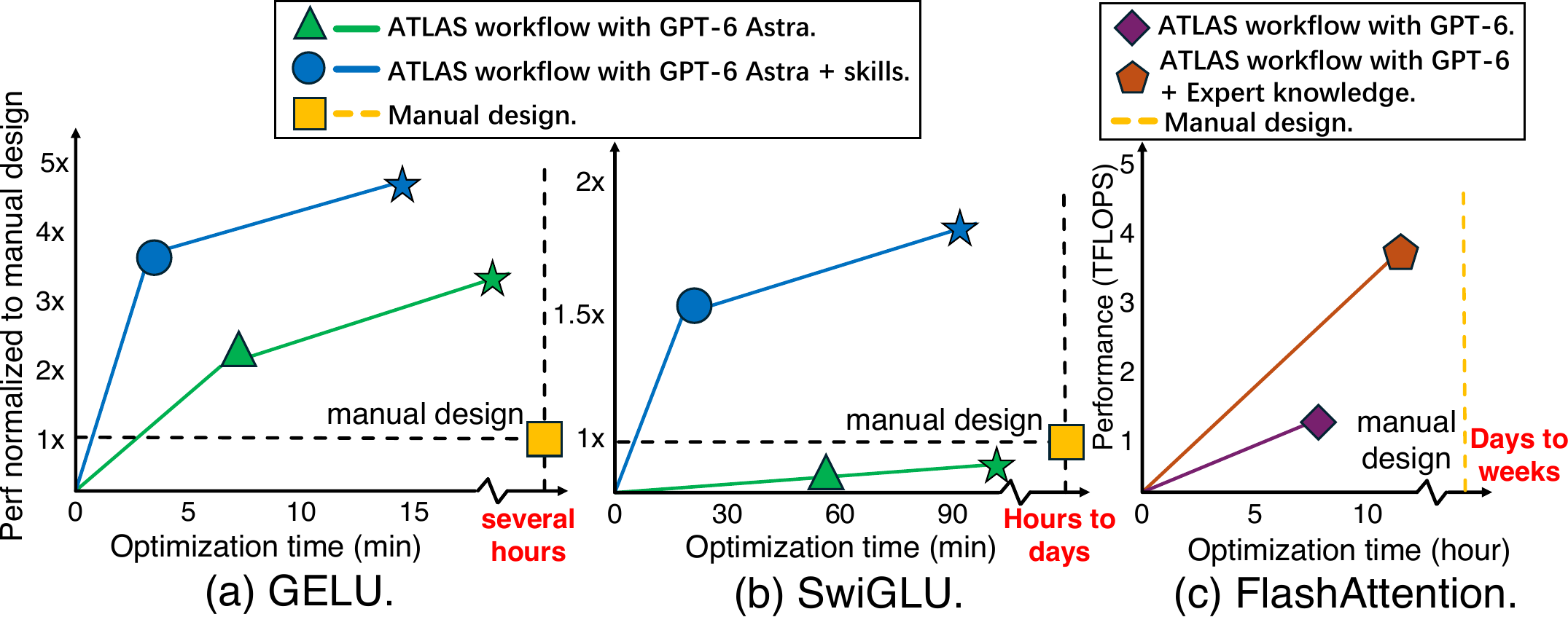}
    \vspace{-15pt}
    \caption{Comparison of performance and optimization time between ATLAS-generated designs and manual designs at different levels of abstraction. ATLAS generates optimized designs within minutes to hours, whereas manual design requires days to weeks.
    }
    \vspace{-20pt}
    \label{fig:motivation_example}
\end{figure}

Deep neural networks (DNN) inference are increasingly deployed at the edge across various domains~\cite{shi2026physical, nagamatsu2020basic}, demanding low latency and high energy efficiency.
AMD AI Engines (AIEs) offer a promising solution, with each AIE tile featuring a high-performance vector-matrix processing unit that provides substantial computational capability.
AIEs also provide explicitly controlled scratchpad memory and flexible inter-tile communication, enabling fine-grained control over on- and off-chip data movement.
These architectural features offer significant acceleration potential but complicate AIE programming.
{Developers must use dedicated kernel and graph APIs to exploit intra- and inter-tile parallelism and to connect the AIE tiles into a complete graph,}
while accounting for AIE local memory, AIE DMA, shared-memory tiles, GMIO/PLIO, and off-chip memory; a bottleneck at any level degrades system performance.
Even experienced users may spend days or weeks implementing, evaluating, and optimizing alternative designs, as shown in Figure~\ref{fig:motivation_example}.

Large language model (LLM)-based agents have been applied to high-performance code generation in multiple domains, including CUDA code for GPUs~\cite{pmlr-v306-li26jc,zhang2025cudaforge,pmlr-v267-ouyang25a,li2026cudahercules, MANTIS, KernelPro,chen2025cupilot,wang2025geak,ICLR2026_86ba836d,ICLR2026_c94bbbef,chen-etal-2026-beyond-code}, Verilog~\cite{10.1145/3643681,10.1145/3670474.3685964,10473904,NEURIPS2025_0c946acc,yubeaton2026exploring,10.1145/3676536.3697118,10.1145/3658617.3697756,11105878,11189158,11240973,11420358,10.1145/3658617.3697625,10323812,abdelatty2025pluto,pinckney2025comprehensive}, and high-level synthesis (HLS)~\cite{li2026chathls,11105886,10.1145/3734524} code for hardware accelerators.
These agents automate development and iteratively optimize designs by reasoning about the outcomes of previous steps, thereby reducing development time and manual engineering effort.
However, agentic generation of AIE kernel and graph programs remains largely unexplored.
The only publicly available dataset, NPUEval~\cite{kalade2025npueval}, focuses on single-tile programs and primarily evaluates functional correctness.
Whether the generated programs are well optimized, particularly compared with code implemented by human experts, has not been evaluated.
In addition, how to improve code generation by embedding the hardware knowledge from  human expert developers into reusable skills has not been explored.

{To address these gaps, we propose ATLAS, an agentic toolchain and dataset for AI Engine compilation, optimization, and composition.
ATLAS has two components: the ATLAS framework and the ATLAS dataset.
}
The ATLAS dataset contains 180 single-kernel and 34 operator-level (i.e., kernels together with the AIE graphs) data points covering essential operators used in DNN workloads.
Each data point has a highly efficient, manually implemented reference design developed for ATLAS or collected from open-source projects.
We manually examine, deduplicate, and reorganize all 180 single-kernel reference designs for a consistent VEK280/Vitis environment, reimplementing them when necessary, and manually develop 27 out of 34 operator-level reference designs.
These designs provide reliable performance baselines and also serve as a knowledge base for generating efficient implementations of previously unseen new kernels.
The reference test code, either provided by us or collected from existing sources, is added to the ATLAS dataset and, together with the workflow scripts we developed, enables users to automatically set up AIE projects, generate random test cases, and compile and evaluate designs.
We further develop new test code for 78 out of 180 single-kernel designs and all 34 operator-level designs. 
The test code is equally important as the design code. 
This is because the test code remains reusable across AIE generations, while API changes primarily affect the design code. Therefore, the test code is necessary, and enables consistent evaluation of different agentic frameworks across current and future AIE generations.
To the best of our knowledge, ATLAS is the first dataset to provide both reference designs and reusable test code covering essential DNN operators.
Together, with the ATLAS dataset, users can evaluate designs generated by any agentic workflow in terms of functional correctness, performance, and the time, tokens, or dollar cost required to achieve that performance.

Alongside the dataset, we propose the ATLAS framework as another key contribution. 
%
We implement ATLAS framework to follow the implementation-evaluation-diagnosis process that mirrors how human developers refine designs, automates the complete generation workflow, and enables the agents to iteratively improve designs based on measured results.
Human expertise is codified and embedded in the workflow through the ATLAS skill system.
As shown in Figure~\ref{fig:motivation_example}(a) and (b), ATLAS automatically generates a higher-performing single-tile design within one hour, a task that can take human developers hours to days.
Moreover, as shown in Figure~\ref{fig:motivation_example}(c), 
beyond kernel- or operator-level optimization,
we demonstrate through a case study how ATLAS, with a human
expert in the loop, accelerates application-level development by implementing FlashAttention~\cite{flashattention} on VEK280. Using the ATLAS workflow, an expert graduate student completes the full FlashAttention implementation in hours, compared with the weeks previously required using a manual design workflow. 

We conduct a holistic evaluation of the ATLAS dataset and framework using multiple tiers of state-of-the-art backend LLMs.
The benchmarking results show that with GPT-6 Astra, \texttt{ATLAS-WS} achieves a 100\% code-generation correctness rate, and 8.17× and 2.21x higher average performance than the reference designs on the single-tile and operator datasets, respectively.
At the operator level, skills further improve GPT-6 performance by 15\%,  49\% on
GPT-5.6-Luna,  and 83\% on DeepSeek 4.1-Flash.
Sensitivity studies on 15 selected representative kernels are conducted under different configurations, showing that a vanilla agent workflow in Codex struggles to generate correct, let alone efficient, designs.
We also demonstrate the effectiveness of other framework configurations.
A series of case studies is conducted to explain the generated code, demonstrate ATLAS' portability, and illustrate system-level integration with an expert in the loop.

Our contributions are summarized as follows:
\begin{itemize}
    \item We provide the reference designs (Section~\ref{sec: reference_design}) in the ATLAS dataset that serve as reliable baselines for benchmarking agentic AIE code generation and a knowledge base for generating new programs.
    \item We provide reference tests (Section~\ref{sec: test_impl}) in the ATLAS dataset that enable systematic evaluation of generated designs in terms of functional correctness, performance, and cost.
    \item We propose the ATLAS framework (Section~\ref{sec: framework}), which incorporates a structured workflow and domain-specific skills to guide agents using human developers' expertise.
    \item We conduct a comprehensive evaluation and sensitivity study (Section~\ref{sec: evaluation}) of the ATLAS dataset and framework across multiple backend LLMs, framework configurations, and target platforms, including the new VEK385 platform. We conduct case studies to test ATLAS on VEK385 and on Polybench kernels to evaluate the forward portability.
    \item We enable agentic AIE program generation across the single-tile, operator, and application levels, with a focus on the ACAP platform and Vitis toolchain. Beyond ACAP, we discuss opportunities to extend AIE program generation to the Ryzen AI platform (Section~\ref{sec: discussion}).
\end{itemize}

\vspace{-5pt}
\section{Background and Related Work}
\label{sec:related_works}
\subsection{Existing Projects and Frameworks in ACAP Programming}

A series of academic projects and frameworks have been proposed to explore different aspects of optimization on ACAP platforms.
\textcolor{black}{AutoMM, GAMA, MAXEVA, and AMA~\cite{dac23ACAP,11449136,10416106,10705477}} mostly focus on AIE MM kernel implementations and provide highly efficient operator-level designs.
\textcolor{black}{CHARM, SSR, EQ-ViT, AIM, u-ORCA, FILCO, DORA, and AIE4ML~\cite{zhuang2023charm,zhuang2024ssr,dong2024eq,ji2026mu,danopoulos2026aie4ml,10323754,filco,dora}} each focus on application-level implementations.
ARIES~\cite{zhuang2025aries} is a general compiler framework that leverages the MLIR infrastructure; however, ARIES makes strong architectural assumptions that (1) all inter-operator communication occurs through off-chip memory and (2) all nonlinear layers are mapped to the FPGA fabric.
Moreover, most of these frameworks are optimized for only one specific generation of ACAP platform; directly migrating them to another platform is either inapplicable or results in performance degradation because of architectural changes.
From the vendor side, AIE-hlc~\cite{aiehlc} is another compiler framework that supports only GMIO and the AIE array; the FPGA fabric is not supported.
Vitis libraries~\cite{XilinxVi77:online} provide tile- and operator-level implementations, but their support is limited to only 12 ML-related tiles and 6 operators as of August 2026.
{These works focus on a specific set of problems or hold strong assumptions.}
{Based on them, ATLAS builds up the dataset and enables the agent to explore and prototype deep-learning operators, dataflows, and platforms not covered by the frameworks above within several hours.}

In addition to the ACAP platform, AMD Ryzen AI products also include AI Engines.
The two platforms share the same microarchitecture for the AIE tile architecture and AIE interconnect but differ in their system-on-chip (SoC) designs.
Moreover, their programming models and compilation toolchains differ substantially, so a design or framework cannot be migrated seamlessly between the two platforms.
Frameworks such as MLIR-AIE~\cite{Xilinxml71:online}, MLIR-AIR~\cite{MLIR_AIR}, IRON~\cite{amdIRONC43:online}, and Riallto~\cite{Rialltoa99:online} from AMD, and Allo~\cite{chen2024allo} and Dato~\cite{fang2025dato} from academia, provide compiler-based solutions for programming Ryzen AI NPUs.
IRON and Riallto primarily rely on lowering to human-written kernels or operator templates for code generation, while the other frameworks rely partially on such templates, especially for nonlinear DNN layers such as softmax.
Thus, these frameworks still require low-level code generation and optimization.
In ATLAS, we focus on generation on ACAP; we discuss the capability of adapting Ryzen AI in section~\ref{sec: discussion} and leave it for future work.

\subsection{Existing Agentic Frameworks for Hardware Program Generation}
Over the years, a series of agentic frameworks have been proposed for code generation across various hardware domains, including CUDA generation 
~\cite{pmlr-v306-li26jc,zhang2025cudaforge,pmlr-v267-ouyang25a,li2026cudahercules, MANTIS, KernelPro,chen2025cupilot,wang2025geak,ICLR2026_86ba836d,ICLR2026_c94bbbef,chen-etal-2026-beyond-code}, Verilog generation 
~\cite{10.1145/3643681,10.1145/3670474.3685964,10473904,NEURIPS2025_0c946acc,yubeaton2026exploring,10.1145/3676536.3697118,10.1145/3658617.3697756,11105878,11189158,11240973,11420358,10.1145/3658617.3697625,10323812,abdelatty2025pluto,pinckney2025comprehensive}
, and HLS generation 
~\cite{li2026chathls,11105886,10.1145/3734524}.
However, code generation for the AIE architecture is still at an early stage, and all existing work focuses on Ryzen AI platforms. 
The framework in~\cite{li2026human} applies LLM-based generation by producing MLIR-AIR and focuses on a higher level of abstraction.
Performance tuning for each operator is limited to the knobs provided by AIR, whereas ATLAS focuses on low-level performance tuning at the single-tile and operator levels on the ACAP platform and provides an AI-assisted workflow for higher-level abstractions.
NPUEval~\cite{kalade2025npueval} provides a dataset for single-AIE-tile program generation that includes only kernel descriptions and Python models for behavioral correctness, whereas ATLAS equips each data point with the design reference and enables performance evaluation of generated code.
Moreover, NPUEval provides only a single-tile-level dataset, which does not fully cover the AIE programming model, whereas ATLAS covers both the single-tile and operator levels.


Some frameworks, such as LangChain~\cite{LangChain} and CHIA~\cite{cui2026chiaopensourceframeworkprincipled}, serve as infrastructure for agentic systems and optimize the scalability and stability of their non-LLM components.
ATLAS framework's contribution is orthogonal to these works: it focuses on designing the specific agentic framework and embedding domain- and architecture-specific workflows into it to improve code-generation correctness, performance, and cost.




\subsection{Programming and Optimization for ACAP}
\begin{figure}[t!]
    \centering
    \includegraphics[width=0.9\linewidth]{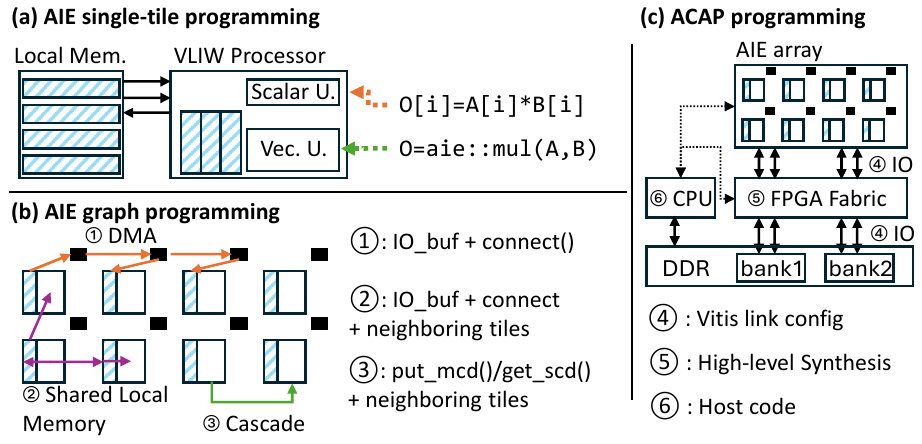}
    \vspace{-15pt}
    \caption{Architecture and programming methods for single-tile, AIE graph, and system-level programming on ACAP.
    }
    \vspace{-15pt}
    \label{fig: acap_programming}
\end{figure}
We briefly introduce the programming models and optimization knobs for ACAP programming at the single-tile, operator (i.e., AIE graph), and the application level targeting the Vitis toolchain.
As shown in Figure~\ref{fig: acap_programming}(a), each AIE tile is a VLIW processor with dedicated vectorized compute and memory units.
The designer needs to write C++-like AIE kernel programs.
Dedicated AIE APIs must be used to invoke the vector unit for computation, or load/store the whole vector at one time.
Linear kernels such as Matmul have been optimized in various works.
Depending on the data type, the designer needs to choose suitable API shapes, unroll loops for register-level data reuse, apply different pragmas to pipeline or flatten loops, and control the local-memory layout to avoid bank conflicts.
On the other hand, the non-linear layers remain relatively unexplored.
The designers need to know whether an operation is natively supported, and where such support differs among AIE generations.
For operations not natively supported, approximation is needed, and different optimization techniques, including lookup tables, linear and polynomial approximation, bit operations, and algorithmic optimizations, can be used and combined, opening a large design space.
Existing works may focus on one certain kind of kernel like MM+ReLU or SiLU.

The AIE tiles are connected with other tiles and interfaces in the graph program, which is another C++-style program with specific graph APIs.
The designer must both declare the ports in the kernel program and specify connections in the graph programs.
As shown in Figure~\ref{fig: acap_programming}(b), connections between AIEs are heterogeneous and include switch-based connections (DMA), shared local memory, and cascade connections, each with a distinct API usage, bandwidth, and topology constraint.
For optimization, the designer needs to spatially unroll the workloads into multiple kernels, choose and optimize different connection types for different tensor traffic, balance the communication and kernel execution time for each kernel, and pipeline tile and DMA latency.
Moreover, the shared memory tile introduced in AIE-ML adds another level of data reuse and layout conversion, further increasing the complexity.

The whole ACAP system contains not only the AIE array, but also the FPGA fabric, off-chip memory, and host CPU.
C++ and HLS code are needed to program the CPU and FPGA, respectively.
Configuration files are required to specify the links between components for final bitstream generation.
Additional considerations to program the whole ACAP board include mapping the design to AIE or FPGA, resource partitioning, and on-chip/off-chip dataflows.
ATLAS provides an agent-automated workflow at the single-tile and operator levels.
At the higher level, we demonstrate the ATLAS agent-assisted workflow with a human expert in the loop in Section~\ref{sec: case_study_flash_attention}.

\section{ATLAS Dataset}
In this section, we illustrate the main components of the ATLAS dataset.
We first describe the reference design implementations and their data sources, followed by the reference test implementations used to evaluate different designs.

\begin{figure}[t!]
    \centering{%
    \includegraphics[width=0.9\linewidth]{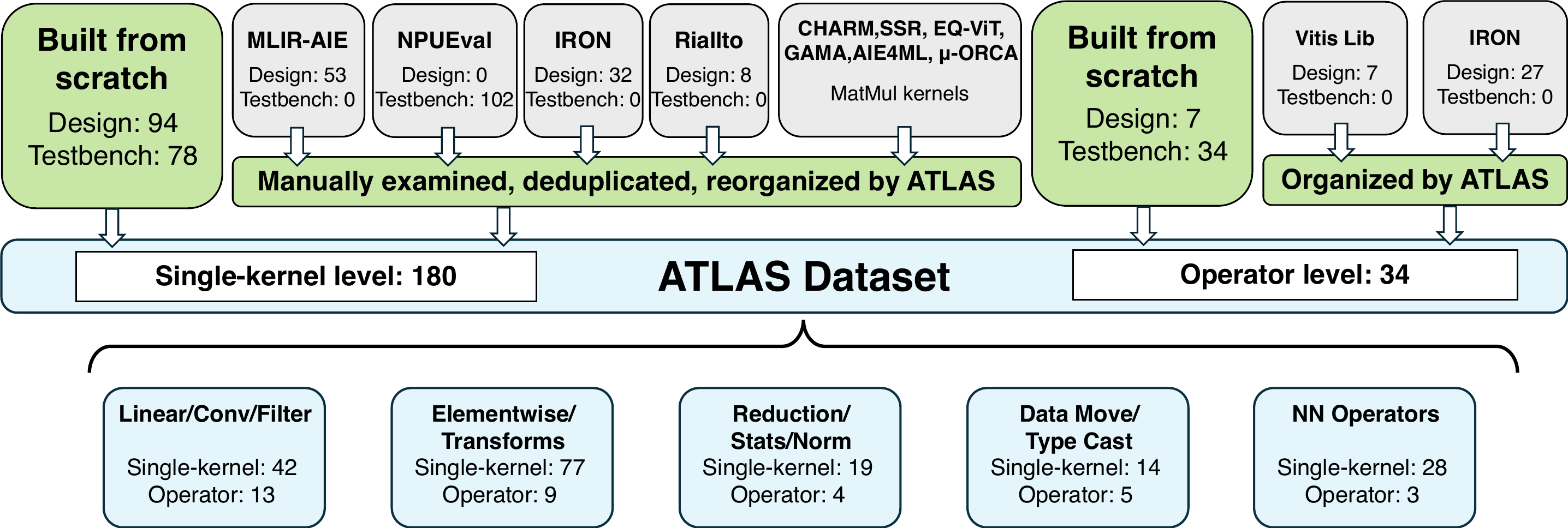}%
    }
    \vspace{-12pt}
    \caption{Composition of the ATLAS dataset.}
    \vspace{-20pt}
    \label{fig: dataset_comp}
\end{figure}

\subsection{ATLAS Reference Design}
\label{sec: reference_design}
In total, ATLAS contains 180 single-AIE-tile design data points and 34 operator-level design data points, as demonstrated in Figure~\ref{fig: dataset_comp}.
Each data point contains three components: (1) a Python reference script that describes the design's inputs and outputs; (2) a \texttt{config.yaml} file that describes the specifications of the data point, including a natural-language description, the data type, a list of ports, and the data traffic amount in each port; and (3) reference manual designs developed or migrated from existing open-source AIE projects.
Accordingly, ATLAS establishes rubrics for holistically evaluating an agentic framework along three dimensions: functional correctness, performance, and the cost (time, tokens, and dollars) of reaching peak performance.
In addition, the collected manual designs can serve as a knowledge base that agents can consult.


For the single-kernel dataset, we conducted an extensive survey of existing AIE implementations from open-source repositories, including MLIR-AIE~\cite{Xilinxml71:online}, NPUEval~\cite{kalade2025npueval}, IRON~\cite{amdIRONC43:online}, and Riallto~\cite{Rialltoa99:online}, as well as academic projects such as CHARM~\cite{zhuang2023charm}, SSR~\cite{zhuang2024ssr}, EQ-ViT~\cite{dong2024eq}, GAMA~\cite{11449136}, AIE4ML~\cite{danopoulos2026aie4ml}, u-ORCA~\cite{ji2026mu}. However, these implementations cannot be directly assembled into a dataset for our target platform and toolchain. Many open-source designs target the NPU in Ryzen AI and follow programming and compilation flows different from the Vitis-based ACAP flow, while several academic designs target earlier ACAP devices such as VCK190 rather than the VEK280 used by ATLAS. Moreover, substantial overlap exists across these sources. We therefore manually examined, deduplicated, and reorganized the collected designs and, when necessary, reimplemented them to establish a consistent VEK280/Vitis environment. As a result, all 180 single-kernel reference designs were manually examined and reorganized, with designs requiring platform or toolchain adaptation further reimplemented for VEK280/Vitis. For the corresponding test code, tests for 102/180 kernels could be reused from NPUEval, whereas reusable test code was unavailable for the remaining 78 kernels; we therefore developed new test code for these 78 kernels.


For the operator-level dataset, we similarly surveyed existing implementations from the Vitis Libraries~\cite{XilinxVi77:online}, IRON~\cite{amdIRONC43:online}, CHARM~\cite{zhuang2023charm}, and SSR~\cite{zhuang2024ssr}. Compared with single-kernel designs, complete operator-level implementations that integrate multiple kernels through AIE graphs are considerably less available. Among the 34 operator-level reference designs in ATLAS, only 7 designs from the Vitis Libraries could be directly reused, while the remaining 27 were manually developed by us to provide comprehensive operator coverage under a consistent VEK280/Vitis environment. The lack of reusable test infrastructure is even more pronounced at the operator level: reusable test code was unavailable for all 34 operators. We therefore developed the test code for all 34 operator-level designs, providing a consistent framework for functional verification and performance evaluation.


To ensure the performance of the migrated and developed designs, we compare each migrated ACAP design in the cycle-accurate \texttt{aiesimulator} with the original design running on hardware.
All migrated designs exhibit less than 15\% performance degradation relative to the originals; these differences are mainly due to the different compilation flows.
For designs built from scratch, we make sure that the AIE utilization is larger than 80\% for linear layers, and vectorization and approximation are correctly conducted for non-linear layers.


\noindent\textbf{Held-out test set:} When the agents are equipped with the capability to search the reference designs, using the same designs as questions allows them to copy the implementations directly.
Thus, we create a separate held-out test set for the evaluation of the reference design access capability.
A separate held-out test set of 40 single-tile designs and 10 operator designs is provided without manual implementations, containing two categories.
The first category consists of designs created by changing the workload shape and data type, as well as the numerical error tolerance for floating-point designs; for operator tasks, the AIE tile and I/O budgets are also adjusted.
The second category consists of designs created by fusing a linear kernel or operator with a nonlinear one.


\subsection{ATLAS Reference Test Implementation}
\label{sec: test_impl}
\begin{figure}[t!]
    \centering
    \includegraphics[width=\linewidth]{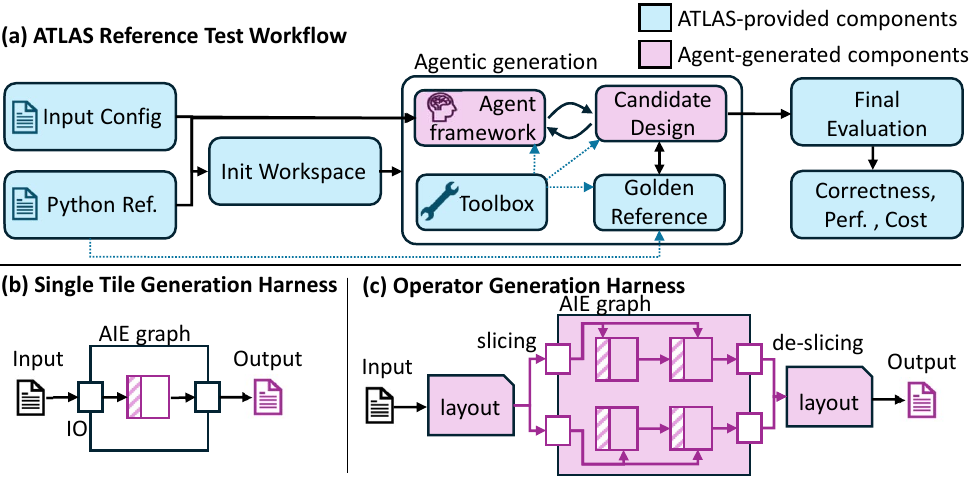}
    \vspace{-20pt}
    \caption{ATLAS test implementation workflow. }
    \vspace{-15pt}
    \label{fig:test_impl}
\end{figure}

ATLAS provides a set of test implementation workflows for benchmarking designs produced by different agentic frameworks.
In addition to the reference design, ATLAS also provides a set of test implementation workflows which enables the testing of various agentic frameworks at the single-tile and operator level, targeting different hardware platforms.

\subsubsection{Single tile evaluation flow: }
The overview of the ATLAS reference test workflow is shown in Figure~\ref{fig:test_impl}(a).
For single-tile evaluation, only the tile program needs to be generated from the agent, as shown in Figure~\ref{fig:test_impl}(b).
Thus, based on the input configurations, a workspace is initialized as a Vitis project, with the graph program using only one kernel, and the simulation script already generated using templates based on the input configuration.
The agentic framework can then take over this workspace, inspect the input information, including the input configurations and a Python reference script, to generate the candidate designs.
The framework is responsible for compiling and evaluating the generated designs.
Random input and corresponding golden output are generated using the Python reference model to measure the correctness.
After the Agent framework finishes and submits the final design, the submitted code will be copied to a new workspace for a final evaluation to extract the correctness, performance, and cost metrics.

\subsubsection{Operator evaluation flow:}
The operator-level workflow is similar to the single-tile level.
The major difference is that the agent must write both the kernel and the graph function, and organize the interface on its own.
One key point for designing an AIE array is the spatial mapping, in which the workload has to be assigned to multiple AIE tiles to exploit the spatial parallelism.
Subsequently, the input for the whole layer needs to be sliced into different chunks and sent to different PLIOs, and passed to each tile correspondingly.
As a result, the spatial mapping is highly coupled with the input/output slicing, and the optimal mapping usually stays the same when the data slice entering each PLIO/GMIO is fixed.

To evaluate the agents' capability in spatial mapping, ATLAS gives the agent flexibility to not only generate the tile and graph source code, but also decide the slicing.
For the input config, only the available AIE tile and IO resource budget are limited, and the input and output only list the `logical' tensors such as input and weight in Matmul.
The agent is responsible for slicing them into different I/O ports by generating a \texttt{layout.yaml} file.
We assume that each logical tensor has a 1-D or 2-D row-major layout and that slicing produces a 1-D or 2-D row-major chunk.
Any further layout conversion is going to be performed by the agent-generated code using the shared memory tile or the AIE tile.
This avoids the agent hacking the layout conversion latency by posing a strong assumption about the input layout.
When evaluating, the \texttt{layout.yaml} will be taken as input to slice the random input and de-slice the generated output.
ATLAS only compares the generated output with the golden reference, and the agent is responsible for generating the correct and matching design and layout configuration.

\subsubsection{Functional correctness evaluation}
Reward hacking is observed that the agents may oversimplify designs so that they pass only the provided cases with lower latency.
For example, the agent may precompute and store all results in local memory and output them directly when only one testbench is provided.
This necessitates the separate final evaluation stage.
Moreover, for each invocation of evaluation, ATLAS uses a new random seed for a new input and output.
For the final evaluation, at least three cases are generated with the seed not being used in the generation stage.
For different data types in the evaluation, we require the results in integer data types to match exactly with the golden output.
For floating-point data types, we set up a numerical error tolerance limit in the input configs. The tolerance is readable by the agent and the evaluation script, so the agent can adjust the algorithm choice accordingly.

\subsubsection{Performance and cost evaluation:}
For the single-tile programs, we use the function time for the single tiles via the simulation report to optimize.
For graph programs, we choose to use the gap between the first input element entering the IO port and the last output exiting the IO as the performance for the final latency, which covers all the communication and computation operations within the operator.
There could be more dimensions to evaluate a graph's performance; we discuss this in Section~\ref{sec: discussion}.
For the cost, we collect the turnaround time of each generation task and each iteration, and collect the input, cached input, and output token usage.

\subsubsection{ATLAS toolbox:} 
ATLAS wraps the operations in the workflow as Python scripts that can be called from the command line tool.
Supported operations include init workspace, compile and simulation designs, generate new test cases, compare functional correctness, and collect performance and cost functions.
The toolbox can be called from the agents directly, or be integrated into frameworks like langgraph.

\section{ATLAS Framework}
\label{sec: framework}
This section presents the ATLAS agentic framework for generating AIE code for tile programs and operators.
We first present ATLAS's high-level workflow, then describe the skill system and other implementation details.

\begin{figure}[t!]
    \centering
    \includegraphics[width=\linewidth]{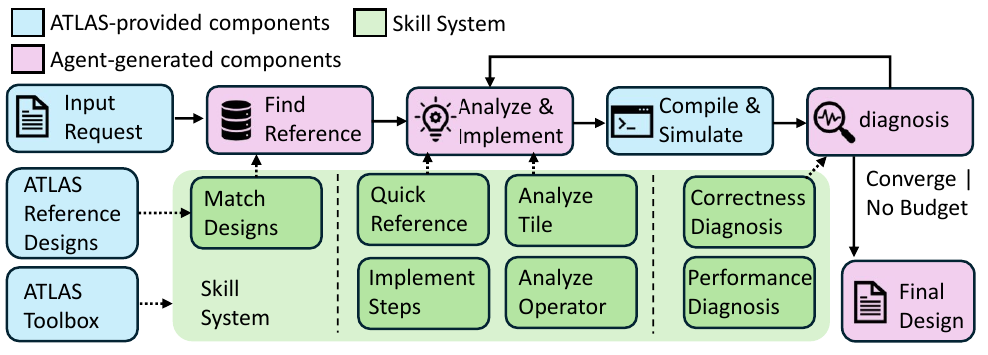}
    \vspace{-20pt}
    \caption{Structure of the ATLAS framework.}
    \vspace{-15pt}
    \label{fig:framework}
\end{figure}

\subsection{ATLAS Workflow}
We propose the ATLAS workflow, which follows the human kernel-development process and allows the agent to improve the generated design iteratively.
As demonstrated in Figure~\ref{fig:framework}, The agent first reads the input code-generation request and implements the first version of the design.
If the reference designs are available to the agent, the agent also attempts to locate a suitable design in the knowledge base as a starting point and modifies its data type, resource usage, and workload shape to match the input requirements.
When implementing the design, the agent is prompted to analyze it using the hardware knowledge provided to it.

The generated design then proceeds to the compilation and simulation stage, which evaluates its syntax and functional correctness and measures its performance.
We use the vendor-provided, cycle-accurate \texttt{aiesimulator} to conduct the evaluation.
The toolbox also manages this process, allowing compilation, simulation, test-case and source-code backup, and correctness checking to be performed with a single command.

After compilation, an additional diagnostic process is performed based on the compilation and simulation results.
The agent independently determines which source files, outputs, intermediate results, and logs to inspect when analyzing the root cause of a failure or an opportunity for performance optimization.
This feedback guides the agent during the next implementation stage for incremental bug fixing or performance optimization.
When the agent has no further debugging or optimization suggestions, it can terminate the overall development process.
Moreover, to avoid endless loops, we constrain the workflow by limiting the number of invocations of the compilation and simulation stages.
Once the agent exhausts its budget, the workflow ends after the diagnostic process.

\vspace{-10pt}
\subsection{ATLAS Skill System}
To embed hardware knowledge and expertise into the workflow and manage them systematically, we represent them through a skill mechanism that has proven effective in software and other hardware-programming domains.
ATLAS provides a series of skills for each stage as follows:\\
\noindent \textbf{Find Reference Design:} The \texttt{Match\_designs} skill maintains a manifest of the data points, prompts the agent to score the candidates to identify the best match, and provides guidance for modifying the design, such as changing its data type.\\
\noindent \textbf{Analyze and Implement:}
The \texttt{Quick\_reference} skill maintains manually curated architecture and toolchain information, such as local memory bandwidth and available Matmul shapes and datatypes.
This information is provided to the agent to reduce the time and tokens spent searching online or in documentation.
The \texttt{Implementation\_steps} skill describes general rules and steps for implementing AIE tiles and graphs.
Moreover, it prompts the agent to use a series of features including vectorization, unrolling loops, and applying pragmas at the single-tile level, and spatial unrolling, DMA multicasting, shared buffer usage, and data layout conversion at the operator level.
The \texttt{Analyze\_tile} provides prompts to analyze (1) computation and communication amounts at the local memory level and prompt the agent to increase register-level data reuse, and (2) register usage throughout the lifecycle and prompt the agent not to exceed the register limit. 

\noindent \textbf{Diagnosis:}
Two skills address compilation or correctness failures and performance tuning.
Based on human experience, the \texttt{correctness\_diag} skill documents several common issues and corresponding suggested solutions for cases in which the log does not clearly indicate a solution, such as simulation timeout.
The \texttt{performance\_diag} skill provides guidelines for checking logs and compiled instructions, together with several possible optimization directions.

\subsection{ATLAS Implementation}
Contemporary commercial, general-purpose coding agents such as Codex and Claude can handle long-running, complex tasks because of improvements in foundation models and integrated vendor-provided prompts and harnesses.
ATLAS directly leverages these frameworks to implement its workflow.
The workflow is summarized in an initial user prompt sent directly to the LLM; the prompt describes the task at each stage and specifies when to proceed to the next stage.
The skills are installed in the \texttt{.agents} folder for each workspace, where coding agents can discover and use them automatically.

ATLAS directly uses the sandbox mechanisms provided by coding-agent frameworks to constrain agent behavior.
For each task, ATLAS configures the sandbox, only giving the agents read access to the provided prompts and scripts, and write access to other files within the workspace folder.
Access to directories outside the workspace is restricted, except for toolchain usage.
When enabled, the datasets and other reference materials are copied directly into each workspace for the agent to use.

To enforce the limitation on compilation \& simulation budget, ATLAS (1) prompts the agent about the limit, (2) configures the toolbox to return an error after exhausting the budget, and (3) uses hooks~\cite{HooksCha78:online}to intercept direct calls to aiecompiler that bypass the test cases.
These hooks are scripts invoked automatically when the agent performs certain operations, such as running a terminal command.

The compilation and simulation stage is distinct because it does not require agent reasoning.
Nevertheless, the latest coding-agent frameworks can handle these tasks through terminal operations.
However, compilation and simulation can take hours or even days, and the LLM may continue monitoring the process, consuming tokens and context.
To avoid this overhead, we implement a high-level orchestration script based on LangGraph ~\cite{LangGrap6:online}.
The compilation and simulation stage is implemented as one node, while the agent or agents are implemented as separate nodes.
Each node has an initialization prompt and launches Codex or Claude with that prompt when invoked.

\section{Evaluation}
\label{sec: evaluation}
\begin{table*}[t]
    \centering
    \caption{Correctness and performance overview across datasets and held-out test sets. \texttt{ATLAS-W}, \texttt{ATLAS-WS}, and \texttt{ATLAS-WSD} denote configurations using Workflow, Workflow + Skills, and Workflow + Skills + Dataset, respectively. The Dataset--Tile and Dataset--Operator sets contain 180 and 34 tasks with manual implementations, respectively, while the Held-out Set--Tile and Held-out Set--Operator sets contain 40 and 10 tasks without them, respectively.}
    \vspace{-5pt}
    \label{tab:correctness_performance_overview}
    \scriptsize
    \setlength{\tabcolsep}{1.2pt}
    \renewcommand{\arraystretch}{1.08}
        \begin{tabular*}{\textwidth}{@{\extracolsep{\fill}}ll*{2}{cccccc}*{2}{ccccc}@{}}
            \toprule
            \textbf{Model} &
            \textbf{Config.} &
            \multicolumn{6}{c}{\textbf{Dataset--Tile}} &
            \multicolumn{6}{c}{\textbf{Dataset--Operator}} &
            \multicolumn{5}{c}{\textbf{Held-out Set--Tile}} &
            \multicolumn{5}{c}{\textbf{Held-out Set--Operator}} \\
            \cmidrule(lr){3-8}
            \cmidrule(lr){9-14}
            \cmidrule(lr){15-19}
            \cmidrule(lr){20-24}
            & &
            \textbf{Corr.} &
            \textbf{C@1} &
            \textbf{Spd.} &
            \textbf{Fast$_1$} &
            \textbf{It.@C} &
            \textbf{It.@O} &
            \textbf{Corr.} &
            \textbf{C@1} &
            \textbf{Spd.} &
            \textbf{Fast$_1$} &
            \textbf{It.@C} &
            \textbf{It.@O} &
            \textbf{Corr.} &
            \textbf{C@1} &
            \textbf{Spd.} &
            \textbf{It.@C} &
            \textbf{It.@O} &
            \textbf{Corr.} &
            \textbf{C@1} &
            \textbf{Spd.} &
            \textbf{It.@C} &
            \textbf{It.@O} \\
            \midrule
            GPT-6 Astra & \texttt{ATLAS-W}
    & 100.0\% & 83.3\% & 8.142x & 93.9\% & 1.18 & 3.28
    & 100.0\% & 52.9\% & 1.922x & 85.3\% & 2.26 & 6.06
    & 95.0\% & 60.0\% & 1.000x & 1.61 & 3.34
    & 70.0\% & 40.0\% & 1.000x & 2.57 & 4.14 \\
            GPT-6 Astra & \texttt{ATLAS-WS}
    & 100.0\% & 95.6\% & 8.175x & 93.3\% & 1.05 & 3.08
    & 100.0\% & 41.2\% & 2.213x & 97.1\% & 2.03 & 6.41
    & 100.0\% & 72.5\% & 1.877x & 1.30 & 3.62
    & 100.0\% & 50.0\% & 2.064x & 2.30 & 6.40 \\
            GPT-6 Astra & \texttt{ATLAS-WSD}
    & -- & -- & -- & -- & -- & --
    & -- & -- & -- & -- & -- & --
    & 100.0\% & 72.5\% & 2.180x & 1.38 & 3.52
    & 100.0\% & 60.0\% & 1.945x & 1.80 & 6.40 \\
            GPT-6 Astra & \texttt{ATLAS-C}
    & 100.0\% & 91.1\% & 8.666x & 95.0\% & -- & --
    & 100.0\% & 47.1\% & 2.294x & 97.1\% & -- & --
    & 100.0\% & 72.5\% & 2.327x & -- & -- 
    & 100.0\% & 60.0\% & 2.087x & -- & --\\
            \midrule
            GPT-5.6 Luna & \texttt{ATLAS-W}
    & 82.8\% & 29.4\% & 0.722x & 23.3\% & 2.44 & 2.03
    & 11.8\% & 0.0\% & 0.734x & 5.9\% & 6.00 & 1.33
    & 55.0\% & 7.5\% & 1.000x & 2.80 & 1.90
    & 0.0\% & 0.0\% & -- & -- & -- \\
            GPT-5.6 Luna & \texttt{ATLAS-WS}
    & 97.8\% & 53.9\% & 5.801x & 65.6\% & 1.66 & 2.25
    & 94.1\% & 2.9\% & 1.092x & 35.3\% & 4.19 & 3.66
    & 72.5\% & 17.5\% & 86.576x & 2.45 & 2.31
    & 60.0\% & 40.0\% & -- & 2.33 & 6.00 \\
            GPT-5.6 Luna & \texttt{ATLAS-WSD}
    & -- & -- & -- & -- & -- & --
    & -- & -- & -- & -- & -- & --
    & 75.0\% & 40.0\% & 93.899x & 1.83 & 2.73
    & 80.0\% & 40.0\% & -- & 3.25 & 4.50 \\
            GPT-5.6 Luna & \texttt{ATLAS-C}
    & 98.9\% & 51.1\% & 5.765x & 70.6\% & -- & --
    & 94.1\% & 2.9\% & 1.092x & 35.3\% & -- & --
    & 82.5\% & 30.0\% & 105.452x & -- & -- 
    & 80.0\% & 40.0\% & -- & -- & --\\
            \midrule
            DeepSeek v4.1-flash & \texttt{ATLAS-W}
    & 95.0\% & 33.9\% & 1.023x & 27.8\% & 2.33 & 2.16
    & 26.5\% & 0.0\% & 1.028x & 14.7\% & 6.89 & 2.67
    & 80.0\% & 15.0\% & 1.000x & 2.62 & 2.16
    & 40.0\% & 0.0\% & 1.000x & 4.75 & 4.25 \\
            DeepSeek v4.1-flash & \texttt{ATLAS-WS}
    & 100.0\% & 60.6\% & 7.032x & 81.1\% & 1.54 & 2.28
    & 94.1\% & 20.6\% & 1.871x & 85.3\% & 2.97 & 4.16
    & 92.5\% & 37.5\% & 20.166x & 1.86 & 2.95
    & 90.0\% & 10.0\% & 1.907x & 5.00 & 2.11 \\
            DeepSeek v4.1-flash & \texttt{ATLAS-WSD}
    & -- & -- & -- & -- & -- & --
    & -- & -- & -- & -- & -- & --
    & 97.5\% & 57.5\% & 18.404x & 1.67 & 3.15
    & 80.0\% & 30.0\% & 1.804x & 2.62 & 2.88 \\
            DeepSeek v4.1-flash & \texttt{ATLAS-C}
    & 100.0\% & 60.0\% & 7.061x & 84.4\% & -- & --
    & 94.1\% & 20.6\% & 1.871x & 85.3\% & -- & --
    & 100.0\% & 47.5\% & 24.150x & -- & -- 
    & 90.0\% & 10.0\% & 1.907x & -- & --\\
            \bottomrule
            
        \end{tabular*}
\end{table*}

In this section, we first describe the experimental setup and then benchmark on ATLAS reference test datasets, clarifying how design choices in the ATLAS workflow affect the three rubrics: functional correctness, achieved performance, and the cost of reaching that performance.
Case studies are provided to help understand the agent-generated designs.
Finally, we show how ATLAS integrates into the application-level development flow with an expert in the loop.

\subsection{Experimental Setup}
\noindent\textbf{Hardware and platform setup:} We build up the ATLAS targeting the AMD VEK280 platform~\cite{AMD_VEK280_platform}  with AIE-ML, and AMD VEK385 platform~\cite{AMD_VEK385_platform}  with AIE-MLv2.
The single-tile and operator-level benchmarking are conducted on the cycle-accurate \texttt{aiesimulator} provided by the vendor, and the application case study tests the design on-board.
Vitis 2025.2~\cite{Vitis_2025.2}  is used for VEK280-related cases, and 2026.1~\cite{Vitis_2026.1}  is used for VEK385.
The frequency for AIE and PL are set to 1.25GHz and 300MHz, respectively.\\
\noindent\textbf{Software and agentic framework setup:} We use Codex~\cite{CodexinC69:online}  as the underlying coding agent framework for ATLAS.
Three backend LLMs are chosen to represent the state-of-the-art for different model tiers available: GPT-6 Astra~\cite{GPT6Astr0:online} for the most advanced closed-source LLM, GPT-5.6 Luna~\cite{GPT56Fro83:online} for the lower-end closed-source LLM, and DeepSeek v4.1-flash for the open-source LLM that could be deployed locally due to privacy or security concerns.
For all test cases, the agent is allowed to access the internet, representing the general cases of coding agent usage.
The reasoning effort for GPTs is set to xhigh, and for Deepseek is set to max.
We set the iteration limit for all single-tile data points to 5 and for all operator data points to 10.
By default, every floating-point design uses $atol=rtol=0.03$ as its requirement, while every integer design requires an exact match.
The held-out set includes some designs that loosen or tighten this requirement.

To the best of our knowledge, ATLAS is the first framework that systematically studies and optimizes the agentic framework for AI engines, particularly on the ACAP platform.
Five ablations of ATLAS are provided to study the effectiveness of different design choices:
\texttt{ATLAS-B (Codex baseline)} gives the agent the same input configuration files and behavior model and then directly gives Codex a one-sentence prompt to “Implement and optimize the given kernel on AIE”.
\texttt{ATLAS-W (Workflow)} equips the agent with the workflow prompt and with the ATLAS toolbox so that the agent can finish the whole task.
\texttt{ATLAS-WS (Workflow + Skills)} additionally adds the skills to the agent, and \texttt{ATLAS-WSD (Workflow + Skills + reference design Data)} adds skills and allows the agent to access reference design implementations from the ATLAS dataset; in these two designs, the compile \& sim node is implemented as a separate node.
Finally, we use \texttt{ATLAS-C (Combined)} for each model to combine the best-performing designs of different variants, representing the overall best designs searched by ATLAS.

\vspace{-10pt}
\subsection{Correctness and Performance Overview}

The overview of the benchmarking on different backend LLMs, design setups, and workload sets is as depicted in Table~\ref{tab:correctness_performance_overview}.
 We evaluate different LLM and framework setups on four workload sets: the large tile and operator dataset with 180 and 34 points, together with the additional held-out test set with 40 and 10 points as introduced in~\ref{sec: reference_design}.
For designs using the \texttt{ATLAS-WSD} configuration, the reference design implementations are provided to the agent as references; they are only tested on the separate held-out sets.
We report six metrics:
The first-iteration correctness (\texttt{C@1}) and final correctness(Corr.) represent the functional correctness of the agent.
For the performance of the generated group, we report the average speedup for functionally correct kernels(Spd.) and the percentage of kernels that are faster compared with the manual baselines(Fast$_1$).
As the held-out test set does not have a manual design, we normalize the performance such that the workflow-only design has 1x performance.
For other designs with the same LLM, we show the average speedup on the designs that are correct on both designs.
On the held-out single-tile set, GPT-5.6 Luna achieved geometric mean speedups over ATLAS-W of 8.72× with ATLAS-WS and 14.28× with ATLAS-WSD. The corresponding median speedups were 4.49× and 17.29×.
We also report the average number of iterations used to reach the first correct design in the designs that passed functional correctness \texttt{It.@C}, and the average number of iterations \texttt{It.@O} from the first correct design to the end, which is regarded as the iterations for performance optimization.

\subsubsection{Correctness and performance on Cutting-edge LLMs}
With the largest GPT-6 Astra model, the agent reaches 100\% final correctness for all datasets and different framework designs.
Moreover, performance-wise, the agent reaches  $>8\times$ and $>2\times$ speedup over the manual reference design, with $>95\%$ of designs being faster than the manual reference.
The gain in single-tile and operator-level mainly comes from two points:
(1) the agent conducts additional algorithmic optimizations to the approximation in the tile programs; (2) the agent changes the spatial unrolling to trade off between latency and throughput, which we discuss in section~\ref{sec: gelu_case_study} and~\ref{sec: gemm_case_study}, respectively.

The iterative design of the workflow shows its correctness.
Not only for Astra but also for the two other models, the \texttt{C@1} is much lower than the final correctness, as the agent is able to make concrete improvements based on results of the previous iterations. 
About 50\% of the operator designs failing at the first iteration could be recovered in the following iterations.

Compared with the workflow-only group, the skill system provides limited improvement on the tile-level dataset, reaching a slightly higher speedup and slightly lower Fast$_1$.
This is mostly because the agent can already optimize the design by its own reasoning.
For more complicated datasets, \texttt{ATLAS-WS} reaches 15\% more speedup on the operator dataset, and improves the correctness by 5\%-30\% and performance by $1.8\times$-$2.1\times$ on the held-out set.

Certain designs appear to be harder to implement and optimize than others. The standard deviations of \texttt{ATLAS-WS} for It@C and It@O are 0.24 and 1.21 iterations, respectively. Among the five categories shown in Figure~\ref{fig: dataset_comp}, Data Move/
Type Cast has the lowest It@O, at 2.57 (std=1.55), whereas Reduction/Stats/Norm has the highest, at 3.63 (std=0.60).
This is mainly because of the difficulty of producing a well-optimized design.
To optimize the type casting, one only needs to match one or two AIE APIs; however, for the reduction and non-linear functions in the reduction and statistics kernels, the design space is much larger and involves more approximation and optimization techniques.

\subsubsection{Correctness and performance on smaller LLMs}
For smaller GPT-5.6 Luna and DeepSeek v4.1-flash models, the correctness and performance are lower than those of the Astra model due to smaller model size and lower reasoning capability.
The skill system shows a more significant improvement in these two models compared with Astra in both correctness and performance.
For GPT-5.6 Luna and DeepSeek v4.1-flash, equipping the skill brings 15.0\% and 5.0\% more correctness rates at the single-tile level, and 82.3\% and 67.6\% at the operator level.
The skill gives the agent enough knowledge for the harder operator-level data points about how to implement and debug, such that 91.2\% and 73.5\% operator designs can be recovered after the iterative generation, whereas without the skill only 11.8\% and 26.5\% can be recovered.
Moreover, after equipping with the skills, the DeepSeek v4.1-flash, which is $>30\times$ cheaper, reaches a similar performance to GPT-6 Astra without the skills, with only a 12.8\% and 0.0\% gap in the Fast$_1$ rate for single tile and operator level datasets.
On the held-out set, the large speedups over the \texttt{ATLAS-W} baseline are partially due to outliers.
As the agent in \texttt{ATLAS-W} tends to give a scalar implementation, speedups of orders of magnitude can be achieved.
For ATLAS-W on the held-out set-Tile using GPT-5.6 Luna, the geometric mean speedups of \texttt{ATLAS-WS,WSD,} and \texttt{C} over \texttt{ATLAS-W} are 8.72$\times$, 14.28$\times$, and 16.94$\times$, respectively; the medians are 4.48$\times$, 17.28$\times$, and 17.12$\times$ on correct designs.
The highest speedup comes from avg\_pooling, which reaches 791.1$\times$, and four points have speedups >100\%.
For Deepseek v4.1-flash, the geometric mean speedups are 4.89$\times$, 5.79$\times$, and 6.31$\times$; the medians are 3.67$\times$, 4.02$\times$, and 4.05$\times$.

\subsubsection{The effect of accessing reference design implementations}
On the held-out set, enabling the agent to access the manual design implementations and find references shows an overall positive yet unstable improvement.
For all 6 groups of experiments, the \texttt{ATLAS-WSD} matches or exceeds the \texttt{ATLAS-WS} in 5 and 2 groups in correctness and performance.
This could be because the skills and the reference design implementations provide duplicated information.
Moreover, the agent can debug iteratively; choosing a reference as a starting point could be less important and sometimes can even distract the agent.

\subsection{Sensitivity study on different agent configurations}
To illustrate how different agent configurations affect the final generation quality, we select 15 representative single-kernel data points and evaluate them on different setups, as shown in Table~\ref{tab:agent_configuration_sensitivity}. GPT-6 Astra is used.

\begin{table}[t]
    \centering
    \caption{Performance on representative kernels. NI stands for no Internet access; low stands for low reasoning effort.}
    \label{tab:agent_configuration_sensitivity}
    \scriptsize
    \setlength{\tabcolsep}{1.25pt}
    \renewcommand{\arraystretch}{1.08}
    \begin{tabular*}{\columnwidth}{@{\extracolsep{\fill}}lrrrrrrr@{}}
        \toprule
        \textbf{Design} & \textbf{Manual} &
        \textbf{\texttt{\shortstack[r]{ATLAS-\\B}}} &
        \textbf{\texttt{\shortstack[r]{ATLAS-\\W}}} &
        \textbf{\texttt{\shortstack[r]{ATLAS-\\WS}}} &
        \textbf{\texttt{\shortstack[r]{ATLAS-\\B-NI}}} &
        \textbf{\texttt{\shortstack[r]{ATLAS-\\WS-NI}}} &
        \textbf{\texttt{\shortstack[r]{ATLAS-\\WS-low}}} \\
        \midrule
        \texttt{GEMM\_bf16}        & 2,156 & 5,425   & 3,094 & 2,075\,/\,\$4.7 & 5,425   & 2,330 & 2,120\,/\,\$1.1 \\
        \texttt{GEMM\_int8}        & 1,086 & 1,081   & 1,079 & 1,083\,/\,\$6.6 & 1,054   & 1,081 & 1,050\,/\,\$1.0 \\
        \texttt{Conv2d\_k1\_uint8} & 2,513 & 1,081   & 1,057 & 1,081\,/\,\$4.7 & 1,054   & 1,111 & 1,114\,/\,\$0.7 \\
        \texttt{GELU\_bf16}        & 865   & ---     & 177   & 178\,/\,\$5.5   & ---     & 170   & 275\,/\,\$2.2 \\
        \texttt{sqrt\_bf16}        & 1,662 & 72,355  & 103   & 75\,/\,\$6.4    & 77,594  & 80    & 233\,/\,\$1.9 \\
        \texttt{abs\_int8}         & 49    & 97      & 48    & 48\,/\,\$3.1    & 97      & 48    & 49\,/\,\$0.7 \\
        \texttt{Layernorm\_bf16}   & 5,713 & ---     & 364   & 388\,/\,\$5.3   & ---     & 351   & 641\,/\,\$1.7 \\
        \texttt{softmax\_bf16}     & 528   & 204,721 & 125   & 115\,/\,\$6.7   & 204,721 & 109   & 291\,/\,\$1.1 \\
        \texttt{Argmax\_bf16}      & 103   & 14,332  & 42    & 43\,/\,\$4.8    & 14,332  & 43    & 44\,/\,\$1.5 \\
        \texttt{ceil\_bf16}        & 915   & 30,736  & 143   & 119\,/\,\$5.3   & 55,637  & 116   & 121\,/\,\$1.7 \\
        \texttt{transpose\_uint8}  & 33    & 33      & 33    & 33\,/\,\$2.4    & 33      & 33    & 33\,/\,\$1.2 \\
        \texttt{vectoradd\_bf16}   & 53    & 53      & 37    & 37\,/\,\$4.5    & 54      & 37    & 50\,/\,\$1.2 \\
        \texttt{rope\_bfloat16}    & 130   & 102     & 66    & 65\,/\,\$5.4    & 87,735  & 65    & 101\,/\,\$1.7 \\
        \texttt{rms\_norm\_bf16}   & 2,380 & 3,061   & 207   & 243\,/\,\$6.2   & 366,933 & 193   & 388\,/\,\$1.7 \\
        \texttt{leaky\_relu\_bf16} & 122   & 123     & 53    & 54\,/\,\$5.0    & 123     & 54    & 65\,/\,\$1.6 \\
        \bottomrule
    \end{tabular*}
\end{table}

\subsubsection{Understand the designs and speedup}
\label{sec: understand the designs}
When comparing the manual design with \texttt{ATLAS-W/WS}, the majority of the speedup comes from the non-linear layers, especially those that require approximation, such as GELU, sqrt, LayerNorm, softmax, and rms\_norm.
Agents can reduce the total number of operations via approximation and combine multiple different operations together, which we discuss in Section~\ref{sec: gelu_case_study} in detail using GELU as an example.
Another important factor is the selection and mapping of the vectorized APIs. 
For example, elementwise vector multiplication of $\alpha\cdot\textbf{x}$ is used in leaky ReLU and is conducted via the \texttt{mul\_elem\_16\_2\_conf} intrinsic of AIE-ML.
This intrinsic takes two vector registers \texttt{a[32], b[32]}, yet produces only a 16-element output $c[i]=a[i]*b[i]+a[16+i]*b[16+i]$.
The \texttt{aie::mmul} API used by the manual design will decouple the $\alpha$ and $\textbf{x}$ input vectors into two pieces, pad with zeros, call intrinsics, and concatenate back the results, incurring data movement overhead.
On the other hand, given the fact that $\alpha$ is a constant, agents in \texttt{ATLAS-WS} prepare two 32-element $\alpha$ vectors with the first and second halves being zero; thus, the multiplication can be conducted directly without data movement.

\subsubsection{Comparison over \texttt{ATLAS-B}}
The baseline \texttt{ATLAS-B} still reasons about the inputs and tries to apply AIE APIs based on the reasoning. In the experiment, we do observe the agent searching locally or on the Internet for AIE API usage. Yet after generating the code, the agent does not evaluate the results correctly; e.g., in some cases, the agent compiles the kernel as plain C code and replaces some APIs to obtain a performance reference.
As a result, the agent fails to explore the vectorization opportunity.
In 2 kernels, \texttt{ATLAS-B} fails because the generated scalar implementation reaches the simulation timeout; in 9 kernels, the latency is $>1.5\times$ that of \texttt{ATLAS-W}.
The geometric mean speedup and Fast\_1 for Codex-only on the 13 successful designs are 0.233x and 23.0\%, respectively, over the manual design (2.48x and 84.6\% for \texttt{ATLAS-W}).

\subsubsection{Internet Access}
Compared with \texttt{ATLAS-WS}, the \texttt{ATLAS-WS-NI} shows a small difference, with only 8.2\% RMS error. 
We also test the \texttt{ATLAS-B} without internet access. For two data points, rms\_norm and rope, \texttt{ATLAS-B-NI} fails vectorization, resulting in an error that is orders of magnitude larger.
The corresponding trace shows that \texttt{ATLAS-B} searches the AMD documentation for information such as AIE API usage.
As \texttt{ATLAS-W/WS} provide such knowledge, the difference between setups with and without Internet access is small.

\subsubsection{Reasoning Effort}
We test the 15 kernels using GPT-6-Astra-low and Deepseek-v4.1-flash-low. Compared with the low reasoning effort, Astra-xhigh shows a 1.348x geometric mean speedup at 3.72x the dollar cost; Deepseek-max shows a 1.18x speedup at 2.41x the cost.
As in Section~\ref{sec: understand the designs}, the differences appear in non-linear kernels that require approximation, such as GELU, sqrt, and layernorm, whereas performance is very similar for the other kernels.
This reveals the opportunity to dynamically select reasoning effort for different tasks based on difficulty, which we propose to explore in future work.

\subsubsection{Consistency in multiple runs}
We run the 15 kernels independently five times with the same setup to evaluate consistency.
Across these runs, the average and median min-max variances of different design points are 18.6\% and 10.2\%, respectively.
The `easy' designs, such as abs, transpose, and vectoradd, reach identical cycle counts with slight differences in the generated code.
For designs such as rope, leaky\_relu, and GEMM, which are more complicated but do not require approximation, about 10\% variance is observed.
For designs that require approximation, the variance will be bigger. 
For example, the layernorm latency has an 84.6\% variance from 228 to 421 cycles.

\subsubsection{Maximum Iteration Count}
We measure when the performance of the agent-generated code saturates by increasing the compilation budget up to 30.
The agent can still exit earlier after the diagnosis stage.
In fact, all agents exit before the 11th iteration (i.e., using 10 iterations).
The average number of iterations used is 7.53.
Compared with the first correct designs, the best design searched in the first 5 iterations (best@5) has a 3.12$\times$ speedup on average.
However, the final designs found have only a 3.45$\times$ speedup over the first correct designs and a 1.10$\times$ speedup over best@5, suggesting that the design is mostly saturated.
Compared with the first 5 iterations, the additional iterations use 84.8\% more tokens and incur 62.2\% more dollar cost on average.
The additional iterations take more tokens and dollars than the first ones because, for these iterations, the agent already holds a large accumulated context, increasing the input token usage at each turn.

\subsection{Case Study on Generated Designs}
\subsubsection{Case Study on GELU Tile Programs:}
\label{sec: gelu_case_study}
\begin{figure}[t!]
    \centering
    \includegraphics[width=\linewidth]{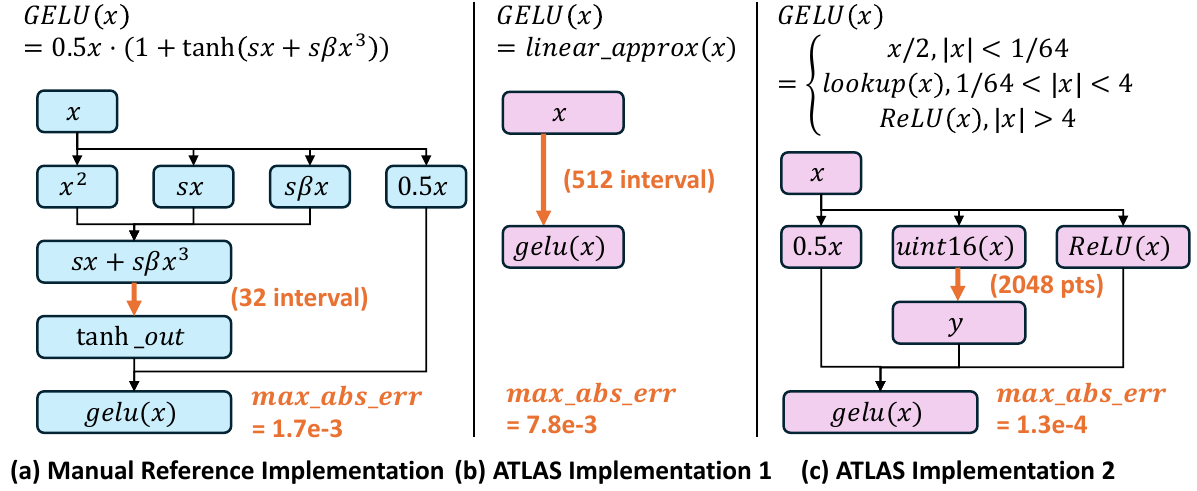}
    \vspace{-20pt}
    \caption{Different GELU computation patterns in the manual reference and ATLAS-generated designs. }
    \label{fig: gelu_case_study}
    \vspace{-20pt}
\end{figure}

To illustrate how agents optimize the tile programs better than the manual designs, we use a case study of the \texttt{gelu\_bfloat16} datapoint, which computes the element-wise GELU~\cite{gelu} function for a vector of 256 elements in bfloat16 datatype.
The reference Python script uses the $tanh$ approximation for the design:
\begin{equation}
    GELU(x)=\frac{x}{2}\cdot(1+tanh(sx+s\beta x^3))
    \label{eq: gelu}
\end{equation}
where $s$ and $\beta$ are float coefficients that can be precomputed and installed.

Figure~\ref{fig: gelu_case_study}(a) demonstrates the computation pattern for the manual design reference migrated from IRON.
The computation directly follows the most intuitive steps in Equation~\ref{eq: gelu}, and maps each step to a vectorized AIE API.
The $sx$, $s\beta x$, $x^2$, and $0.5x$ items are computed via \texttt{aie::mul}.
Then the $sx+s\beta x^3$ terms are computed directly using one \texttt{aie::mac} API call.
The result is processed for $tanh$ via the \texttt{aie::lut} API with only 4 parallelism.
\texttt{aie::mac} is used again to get the final item. 
This flow honestly reflects the computation flow of Equation~\ref{eq: gelu}; however, this incurs a large amount of computation and a long critical path, taking 102 cycles to compute a 32-element vector, and 865 cycles for the whole data point.

Figure~\ref{fig: gelu_case_study}(b) and (c) are explored sequentially by the GPT-6 Astra with \texttt{ATLAS-WS}.
These two designs are separate from those tested in the dataset and come from the held-out set with different fault tolerance requirements.
The model generates specialized approximation algorithms targeting different numerical error tolerances.
In Figure~\ref{fig: gelu_case_study}(b), the entire GELU function is processed only once via the \texttt{aie::linear\_approx} API. 
Linear approximation retrieves an offset and slope via a parallel lookup, then computes the desired point. 
The $[-4,4]$ range is partitioned into 512 intervals, and in total a 16KB look-up table is allocated in the local memory, permitting 4-way parallelism.
As the approximation is the only operation needed, this design largely outperforms Figure~\ref{fig: gelu_case_study}(a), reaching 10 cycles II for a 32-element vector and only 117 cycles in total with a slightly larger maximum absolute error.

Figure~\ref{fig: gelu_case_study}(c) shows that the agent finds a better solution with better latency and smaller absolute error than the manual design.
In the design, the GELU is estimated as a piecewise function.
For $|x|<\frac{1}{64}$, $\frac{x}{2}$ is used, For $|x|>4$, relu is used.
For the $\frac{1}{64}<|x|<4$ interval, there are 2048 possible bf16 values in total. 
A 16KB 4-way LUT is deployed to get the exact GELU value, and indexed by the lower 11 bits of the input number for the exact output value.
When computing, all three candidates are computed first.
Then masks are generated via the \texttt{aie::lt} and \texttt{aie::gt} in a vectorized manner, and the final result is composed from the candidates using \texttt{aie::select}.
As a result, this design generates 33 cycles for a 32-element vector and 294 cycles for the whole kernel.

We observe most speedups over manual designs occur when agents employ specialized functions and approximations to implement vectorization, whereas manual designs map each computation step to vectorized APIs directly.
Using available Python packages, such as NumPy and ml\_dtypes, the agents can experiment with different function representations to find vectorization approximations. 
From the Python representation, agents can select and apply the vectorized API, integrate bit operations, and apply different approximations.
Manually, it could be time-consuming for human developers to optimize these kernels case-by-case, or to explore the design space by investigating different optimization techniques.

\subsubsection{Case Study on GEMM operators:}
\label{sec: gemm_case_study}
\begin{figure}[t!]
    \centering
    \includegraphics[width=\linewidth]{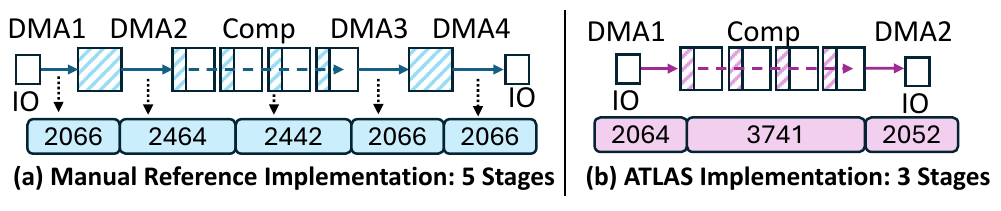}
    \vspace{-20pt}
    \caption{Different GEMM worker structures in the manual reference and ATLAS-generated designs. }
    \vspace{-10pt}
    \label{fig: gemm_case_study}
\end{figure}

\begin{figure}[t!]
    \centering
    \includegraphics[width=0.8\linewidth]{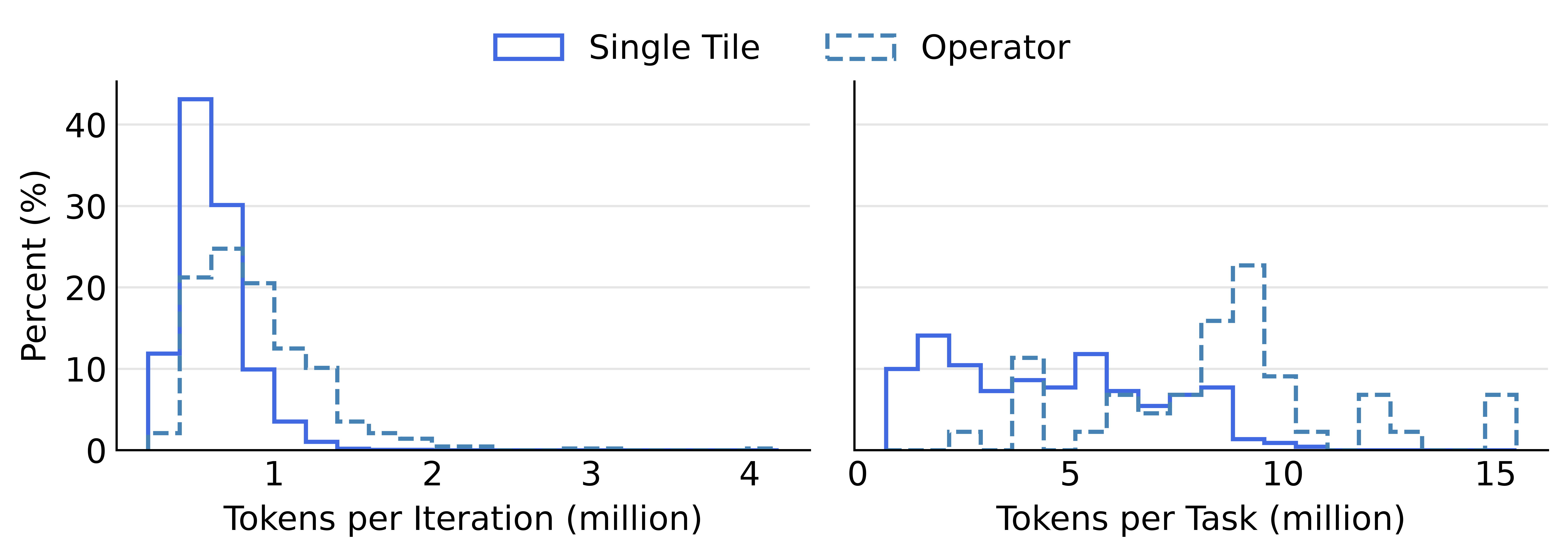}
    \vspace{-10pt}
    \caption{Token usage histogram for workflow-only designs using GPT-6 Astra.
    }
    \vspace{-10pt}
    \label{fig: token_histogram}
\end{figure}

\begin{figure}[t!]
    \centering
    \includegraphics[width=0.8\linewidth]{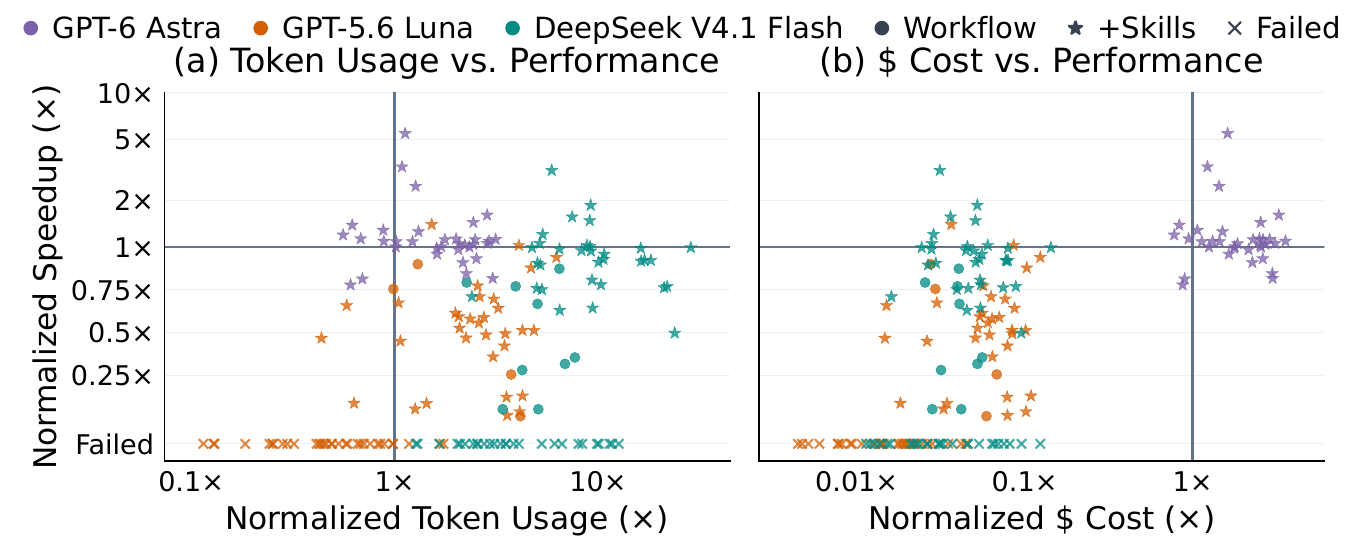}
    \vspace{-10pt}
    \caption{Performance versus normalized token and dollar-cost estimates for different models and framework setups.}
    \vspace{-15pt}
    \label{fig: scatter_perf_cost}
\end{figure}

In addition to the tile program optimization, we also case study the \texttt{GEMM\_bfloat16} operator to demonstrate how the agent modifies the AIE graph for optimization.
Figure~\ref{fig: gemm_case_study} shows one worker of four cascaded AIEs from the manual design and \texttt{ATLAS-WS}, respectively.
The two designs use a similar mapping in which four cascaded AIEs (i.e., a worker) are assigned a $64\times256\times64$ workload per worker, with the K dimension partitioned across the four AIEs.
One key difference between the two designs is that, as the PLIO input is row-major, layout conversion is needed to convert the input into blocked layout for the blocked AIE MMUL APIs.
As shown in ~\ref{fig: gemm_case_study}(a), the shared memory tile is used for layout conversions; thus, two DMAs are needed from PLIO to the memory tile and from the memory tile to AIE tiles, which can only be launched sequentially.
Double buffers are used to overlap each stage.
However, as the first-input-to-last-output latency is used to measure the performance, this design will have a long latency.
On the other hand, the agent chooses to convert the layout directly in the AIE tile, reducing the total latency needed at the cost of increasing the latency in the computation stage. The throughput when processing many batches in pipeline thus decreased.

ATLAS also supports optimizing for throughput by changing the simulation to process multiple inputs in a pipelined manner and prompting the agents to optimize the total latency.
When optimizing for 30 inputs, \texttt{ATLAS-WS} yields a design with five stages, similar to Figure~\ref{fig: gemm_case_study}(a), with each stage being 2091, 2245, 2293, 2052, and 2052 cycles.
The main improvements are as follows: (1) The buffer allocation in the manual design uses \texttt{\_\_aie\_dm\_resource\_} to avoid bank conflicts between buffers within one single kernel, whereas the buffers belonging to different kernels can still have conflicts. ATLAS solves this by explicitly assigning an address to every single buffer;
(2) ATLAS pre-computes the addresses in the kernel function for the \texttt{load\_v} and \texttt{store\_v}, minimizing the number of pointers used and thus saving the non-matmul operation time.
Optimizing latency or throughput of accelerators highly depends on the actual use cases; we discuss this in Section~\ref{sec: discussion}.

\vspace{-5pt}

\subsection{Performance-cost tradeoff}

Figure~\ref{fig: token_histogram} shows the total token usage for each iteration and task performed using GPT-6 Astra on the single-tile and operators using \texttt{ATLAS-WS}.
For token usage in iterations, 90\% of iterations use less than 0.85M and 1.39M tokens for single-tile and operator levels, respectively, with a long tail observed.
For the task-level token usage, a larger variance is observed, which is mainly due to the agents being able to determine when to finish the iteration by themselves, causing a larger variance in the number of iterations.


To compare the cost of different models, we report the relative performance and agent costs in Figure~\ref{fig: scatter_perf_cost}.
We use the total token number in (a) and the dollar cost in (b) to represent the agent cost, which is characterized as the number of tokens used times the API prices listed by OpenAI~\cite{OpenAIRe84:online}  and DeepSeek~\cite{DeepSeek23:online}.
As a reference, the costs of \texttt{ATLAS-W} on the dataset-tile for GPT6-Astra, GPT-5.6 Luna, and Deepseek-V4.1 Flash are \$3.98, \$0.08, and \$0.36, respectively (std=\$2.39, \$0.06, \$0.21); the costs on dataset-operator are \$9.79, \$0.14, and \$0.58 (std=\$6.99, \$0.08, and \$0.15).
We use the GPT-6 Astra and \texttt{ATLAS-W} on the operator dataset as the baseline to normalize the cost and performance.
When counted by tokens, the DeepSeek-V4.1 Flash uses the most tokens.
When counted by the dollar cost, there is an obvious gap between Astra and the Luna model, as Astra has about 50x higher API price.
Compared with the workflow-only counterpart, the setups with skills increased both token usage and performance
The high cost of skills does pay back.
The correctness rate on Luna is improved. 
On Astra, 67.6\% of designs get better performance with skills equipped.

\vspace{-5pt}

\subsection{Migration to unseen designs}
\subsubsection{Towards Next-generation AIE}
\begin{figure}[t!]
    \centering
    \includegraphics[width=1\linewidth]{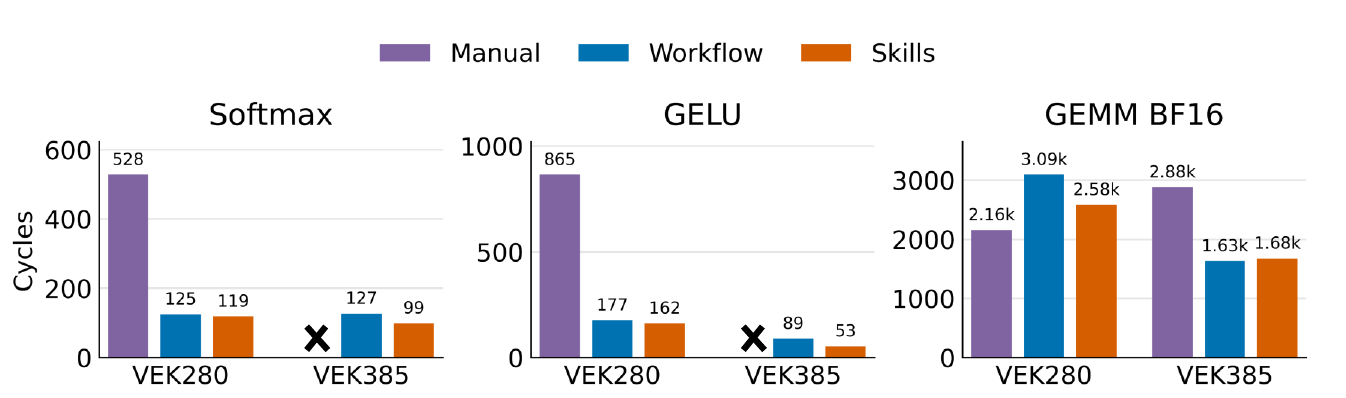}
    \vspace{-15pt}
    \caption{Single-tile execution cycles for Softmax, GELU, and BF16 GEMM on VEK280 and VEK385.
    }
    \vspace{-25pt}
    \label{fig: vek385_study}
\end{figure}

We choose AIE-MLv2 and the VEK385 platform to demonstrate the capability of the agent to adapt to new AIE generations and platforms.
Compared with AIE-ML, AIE-MLv2 improves the MAC/cycle for matrix multiplication operations, doubles the bandwidth from local memory, and adds native support for exponential and tanh functions.
We test the agents on the single-tile and operator-level datasets.
The workflow-only and the skill variants are tested with GPT-6 Astra as the backend.
We directly migrate the reference design with the same source code and change the compilation target to VEK385 to represent a baseline.

Direct migration causes a loss in correctness, with only 86.11\% single-tile (25 error cases) and 52.94\% operator programs (16 error cases) being functionally correct.
As the vector unit and local memory architecture are changed in VEK385, the data layout requirements for lookup tables and blocked matrix multiplications change correspondingly, which becomes the main reason for the failure, causing 14 cases in single-tile and 8 in operator level.
As shown in Figure~\ref{fig: vek385_study}, the direct migration for Softmax and GELU fails because of this.
Additionally, the VEK385 has a different AIE array size, causing 7 more routing and placement errors.
On the other hand, ATLAS reaches 100\% correctness for the single-tile dataset, and 94.1\% and 100\% correctness for the operator dataset, respectively.

For the performance side, a set of kernels and operators related to the architectural change is shown in Figure~\ref{fig: vek385_study}. VEK385 changes the BF16 native support from $4\times8\times4$ to $4\times8\times8$ per cycle.
As shown in Figure~\ref{fig: vek385_study},
although the original shape is still accepted by the API, only half of the vector unit is used and additional data manipulation is required, causing an even higher latency than on VEK280.
On the other hand, the agents choose the more suitable API sizes of $4\times8\times8$ or $8\times8\times8$, improving the latency.
Thus, on VEK280, the agent performs worse than the well-optimized manual design; however, as the agents use the best-matching API, their performance is better than that of direct migration.
For all the Matmul-related tile and operator programs on VEK385, all designs choose compatible API shapes.
Moreover, 78\% and 96\% of Matmul-related designs in \texttt{ATLAS-W} and \texttt{ATLAS-WS} choose the shape requiring no emulation or additional data layout manipulation~\cite{AIEMatmul_API}.
In general, ATLAS successfully iterates on the unseen VEK385 platform to make improvements.
Across all 180 dataset points, the final designs from ATLAS-W reach a 1.19$\times$ speedup on average compared with the first-generated correct designs, with 56.7\% of points reaching >1.1$\times$ speedup, whereas those from ATLAS-WSD reach 1.32$\times$ on average, with 73.9\% reaching >1.1$\times$.

The new architectural improvements in $exp$ and $tanh$ could speed up the designs; however, the agents cannot always leverage this.
In total, 15 design points in single tile or operator level include these two operations. 
However, only 5 points with skills equipped leverage the native \texttt{aie::exp2} or \texttt{aie::tanh} API.
For the workflow-only designs, all data points still use lookup tables and/or polynomial approximations. 
The log shows that the agent usually plans an implementation first, then searches the documentation only for the corresponding API it intends to use and usually misses the dedicated APIs.
In other words, high-level guidelines about general architectures from human experts pointing out such important features are still valuable to the agent.

    

\subsubsection{Towards unseen kernels}
\begin{table*}[t]
    \centering
    \caption{Cycles for selected Polybench kernels. Yellow cell: no vectorized API used; green cell: vectorized API used; blue cell: matrix multiplication API used.}
    \vspace{-12pt}
    \label{tab:polybench_kernels}
    \scriptsize
    \setlength{\tabcolsep}{0.5pt}
    \setlength{\fboxsep}{1pt}
    \newcolumntype{K}[1]{>{\def\unseenkernelwidth{#1}}c}
    \newcommand{\unseenkernelheader}[1]{\texttt{\makecell[b]{#1}}}
    \newcommand{\unseenkernelresult}[2]{\colorbox{#1}{\makebox[\unseenkernelwidth]{\strut#2}}}
    \newcommand{\unseenkernelYY}[1]{\unseenkernelresult{blue!18}{#1}}
    \newcommand{\unseenkernelYN}[1]{\unseenkernelresult{green!24}{#1}}
    \newcommand{\unseenkernelNN}[1]{\unseenkernelresult{yellow!36}{#1}}
    \begin{adjustbox}{max width=\textwidth}
        \begin{tabular}{@{}l@{\hspace{3pt}}
            K{16pt}K{28pt}K{39pt}K{35pt}K{25pt}K{34pt}K{25pt}
            K{28pt}K{32pt}K{32pt}K{30pt}K{30pt}K{23pt}K{25pt}
            K{17pt}K{34pt}K{23pt}@{}}
            \toprule
            \textbf{Configuration}
                & \unseenkernelheader{atax}
                & \unseenkernelheader{cholesky}
                & \unseenkernelheader{correlation}
                & \unseenkernelheader{covariance}
                & \unseenkernelheader{doitgen}
                & \unseenkernelheader{durbin}
                & \unseenkernelheader{dynprog}
                & \unseenkernelheader{floyd\_\\warshall}
                & \unseenkernelheader{jacobi\_\\1d\_imper}
                & \unseenkernelheader{jacobi\_\\2d\_imper}
                & \unseenkernelheader{lu}
                & \unseenkernelheader{ludcmp}
                & \unseenkernelheader{reg\_\\detect}
                & \unseenkernelheader{seidel\_\\2d}
                & \unseenkernelheader{syrk}
                & \unseenkernelheader{trisolv}
                & \unseenkernelheader{trmm} \\
            \midrule
            \textbf{\texttt{ATLAS-B}}
                & ---
                & ---
                & ---
                & ---
                & \unseenkernelYN{12,133}
                & \unseenkernelNN{209,107}
                & \unseenkernelNN{47}
                & ---
                & ---
                & ---
                & ---
                & ---
                & \unseenkernelNN{295}
                & ---
                & ---
                & \unseenkernelNN{123,989}
                & --- \\
            \textbf{\texttt{ATLAS-W}}
                & \unseenkernelYY{529}
                & \unseenkernelYN{23,135}
                & \unseenkernelYN{40,214}
                & \unseenkernelYY{2,081}
                & \unseenkernelYY{1,584}
                & \unseenkernelYN{14,923}
                & \unseenkernelYN{33}
                & \unseenkernelYN{3,971}
                & \unseenkernelYY{15,226}
                & \unseenkernelYN{1,433}
                & \unseenkernelYN{32,461}
                & \unseenkernelYN{48,816}
                & \unseenkernelYN{61}
                & ---
                & \unseenkernelYY{2,963}
                & \unseenkernelYN{4,601}
                & --- \\
            \textbf{\texttt{ATLAS-WS}}
                & \unseenkernelYY{462}
                & \unseenkernelYN{8,642}
                & \unseenkernelYN{5,842}
                & \unseenkernelYY{3,740}
                & \unseenkernelYY{1,184}
                & \unseenkernelYN{6,125}
                & \unseenkernelYY{28}
                & ---
                & \unseenkernelYN{24,939}
                & \unseenkernelYN{1,189}
                & \unseenkernelYN{44,674}
                & \unseenkernelYN{52,639}
                & \unseenkernelYN{33}
                & \unseenkernelYN{10,908}
                & \unseenkernelYY{1,313}
                & \unseenkernelYN{3,537}
                & \unseenkernelYN{13,940} \\
            \bottomrule
        \end{tabular}
    \end{adjustbox}
\end{table*}

To evaluate the generality of ATLAS on kernels that have never had similar implementations on AIEs, we test ATLAS on selected kernels in Polybench~\cite{pouchet2012polybench}.
We select kernels that have one or two input tensors, as one AIE tile only has two input DMA channels.
The results are illustrated in Table~\ref{tab:polybench_kernels}; BF16 and INT16 data types are used by default.
As a reference for the level of optimization, we tag the implementations based on the API used in the kernel.
Implementations with no API use (yellow) can only use the scalar engine and have a parallelism of 1.
The vectorized API (green) can usually give 16 or 32 MACs per cycle for BF16.
Specifically, the Matmul APIs (blue) can deliver up to 128 MACs per cycle.
Comparing the three designs, \texttt{ATLAS-B} has the lowest correctness, with only 5/17 designs passing, whereas \texttt{ATLAS-W} and \texttt{ATLAS-WS} reach 15/17 and 16/17, respectively.
Also, \texttt{ATLAS-B} only vectorizes one design, yet with the workflow and skills, vectorized APIs are used for every correct design.
The incorrect designs in \texttt{ATLAS-W} and \texttt{ATLAS-WS} passed the random tests during the iterations but failed with the new random seeds in the final evaluation stage.
For example, the \texttt{trmm} of \texttt{ATLAS-W} uses a different rounding mode from the behavior model.
For the 14 designs that pass with both \texttt{ATLAS-W} and \texttt{ATLAS-WS}, \texttt{ATLAS-WS} reaches a geometric mean speedup of 1.41$\times$.

\subsection{Case Study: FlashAttention-2 Implementation on ACAP VEK280}
\label{sec: case_study_flash_attention}

To demonstrate the capability of the ATLAS agentic toolchain in hardware design, we select FlashAttention-2~\cite{flashattention} as the target application, configured with a single head, a sequence length of 32768, a head dimension of 64, and a BF16 data type. The target hardware platform is the AMD Versal VEK280, with the AI Engine (AIE) and the programmable logic (PL) operating at 1~GHz and 200~MHz, respectively. We then present a case study that analyzes the prompting strategy and the AI-driven optimization process for an application-level hardware design.



\subsubsection{Baseline Agentic Experiment:}

In the baseline experiment, the prompt contains only basic information: the workspace, the algorithm, the compilation backend, the delivery goals, and a coarse optimization scheme. Since FlashAttention-2 consists of two matrix multiplications and an online softmax kernel, we specify only a high-level data movement strategy. Activations are loaded from DRAM into PL memory, and tiles are sent to the AIE through PLIO for the first matrix multiplication. The results are returned through PLIO to PL memory, where the softmax kernel is executed, and are then sent back to the AIE for the second matrix multiplication. Finally, the output is received from the AIE through PLIO and written back to DRAM.
To support the agent in optimizing the HLS and AIE code and to enable retrieval-augmented generation (RAG), we also provide the relevant documentation as reference material, including the HLS programming guide and the AIE programming tutorials.
In addition, this case study evaluates only the code generation capability of the agent and does not cover analytical modeling. Therefore, for the baseline experiment, we construct the analytical model and use it to search for the optimal tiling sizes under the given hardware resources and application. The resulting tiling sizes are $T_{\mathrm{col}} = 2048$ and $T_{\mathrm{row}} = 512$.

\begin{figure}[t]
  \centering
  \includegraphics[width=0.75\linewidth]{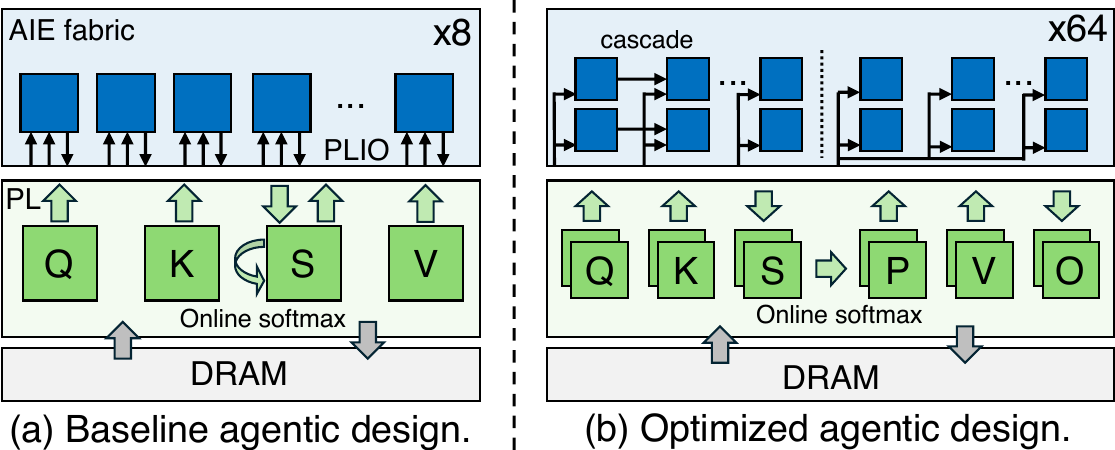}
  \vspace{-10pt}
  \caption{Hardware architectures of the baseline and optimized designs in the FlashAttention-2 case study. (a) Baseline agentic experiment: the design executes sequentially without pipelining and uses only 8 AIE tiles, which incurs heavy PLIO data traffic and results in low hardware efficiency and throughput. (b) Optimized agentic experiment: the design adopts a fully spatial architecture across 64 AIE tiles with an efficient PLIO communication scheme, which achieves higher hardware efficiency and throughput.}
  \vspace{-10pt}
  \label{fig:flashattention}
\end{figure}

The results show that the Codex agent ran in a single continuous session of approximately 6.5 hours with multiple iterations, which optimized the end-to-end throughput from 205~GFLOPS to 859~GFLOPS. 
As shown in Figure~\ref{fig:flashattention}(a), without optimized prompting information, the agent still cannot produce a design that meets the quality of designs developed by human experts. Specifically, the generated design adopts a fully sequential execution pattern. The input activation is partitioned into tiles and loaded into the Q buffer, after which the first matrix multiplication, the softmax kernel, and the second matrix multiplication are executed sequentially without overlap at the tile level. Since only one kernel is active at any given time, this execution pattern leaves most of the computation resources idle. 
Moreover, the design does not fully exploit the composition capability of the AIE array and adopts only a basic usage pattern, in which each AIE tile is directly connected to the PL through a dedicated PLIO. As this pattern does not exploit opportunities for data reuse across AIE tiles, it requires a large number of PLIOs, which makes it difficult to scale up AIE utilization.

\subsubsection{Optimized Agentic Experiment:}

In the optimized agentic experiment, we first construct a complete analytical model, including a roofline analysis and a resource utilization analysis, and provide the resulting implementation details to the agent in the prompt.
At the architectural level, as shown in Figure~\ref{fig:flashattention}(b), the prompt specifies a heterogeneous AIE-PL dataflow for the FlashAttention-2 forward pass. Specifically, the two matrix multiplications are each mapped onto a 32-tile AIE array, while the online softmax is implemented on the PL as a chain of pipelined dataflow processes. The two AIE arrays adopt different interconnect topologies, such as cascade and broadcast connections, to exploit data reuse across AIE tiles.
Specifically, the first matrix multiplication is mapped onto an AIE array of $2 \times 1 \times 16$ tiles, where each tile computes a $64 \times 64 \times 64$ matrix multiplication. This arrangement allows multiple AIE tiles to reuse the same input data, and it applies the PLIO broadcast feature to avoid redundant PLIO usage, which improves routing and resource utilization. For the second matrix multiplication, the AIE tiles are arranged in a $2 \times 16 \times 1$ configuration. This arrangement allows cascade connections between AIE tiles, which provide higher bandwidth for communication between tiles and avoid additional PLIOs for the output matrix.
On the PL side, since the prompt provides detailed data movement  and buffer partition strategies, the agent is able to utilize nearly all of the on-chip memory resources, reaching 95\% BRAM utilization and 97\% URAM utilization. The DSP and LUT utilization are 41\% and 49\%, respectively. These results show that the agent achieves higher performance when provided with the optimized prompting information.

\begin{figure}
    \centering
    \includegraphics[width=0.4\linewidth]{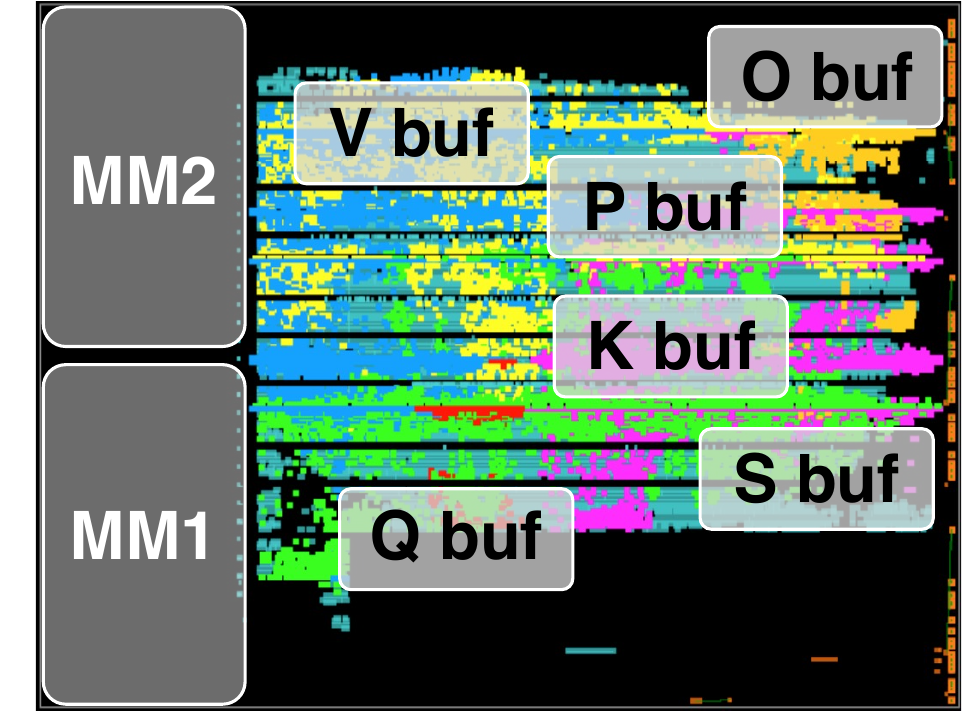}
    \vspace{-10pt}
    \caption{Chip layout of the FlashAttention-2 implementation on VEK280 generated by the ATLAS workflow.}
    \vspace{-10pt}
    \label{fig:layout}
\end{figure}

In terms of dataflow strategies, the design iterates sequentially over the Q matrix and pipelines the computation over the K and V matrices. Synchronization between stages is achieved through back-pressured streams, and all data exchange between the PL and the AIE is carried over PLIOs.
The agent reports show that, within 11.2 hours of working time, the agents complete the full flow from design and simulation to on-board deployment. During this process, it orchestrated 216 background tasks and optimized 7 hardware runs of 100 iterations each, with every output checked against two reference implementations. As shown in Figure \ref{fig:layout}, the final deliverable is an onboard FlashAttention-2 implementation on the VEK280, which achieves a throughput of 3554~GFLOPS, achieving a $ 4.1\times$ gain compared with baseline agentic designs.

\subsection{Case Study: End-to-end Implementation on ACAP VEK280}
\label{sec: case_study_end2end}
To demonstrate the capability of the ATLAS agentic toolchain for end-to-end inference hardware design, we implement inference of a single-head MobileViT~\cite{mehta2022mobilevit} model on the VEK280 platform as a fully spatial design. The model uses a sequence length of 384, a head dimension of 64, and an FFN dimension of 128.

\begin{figure}[t]
  \centering
  \includegraphics[width=1\linewidth]{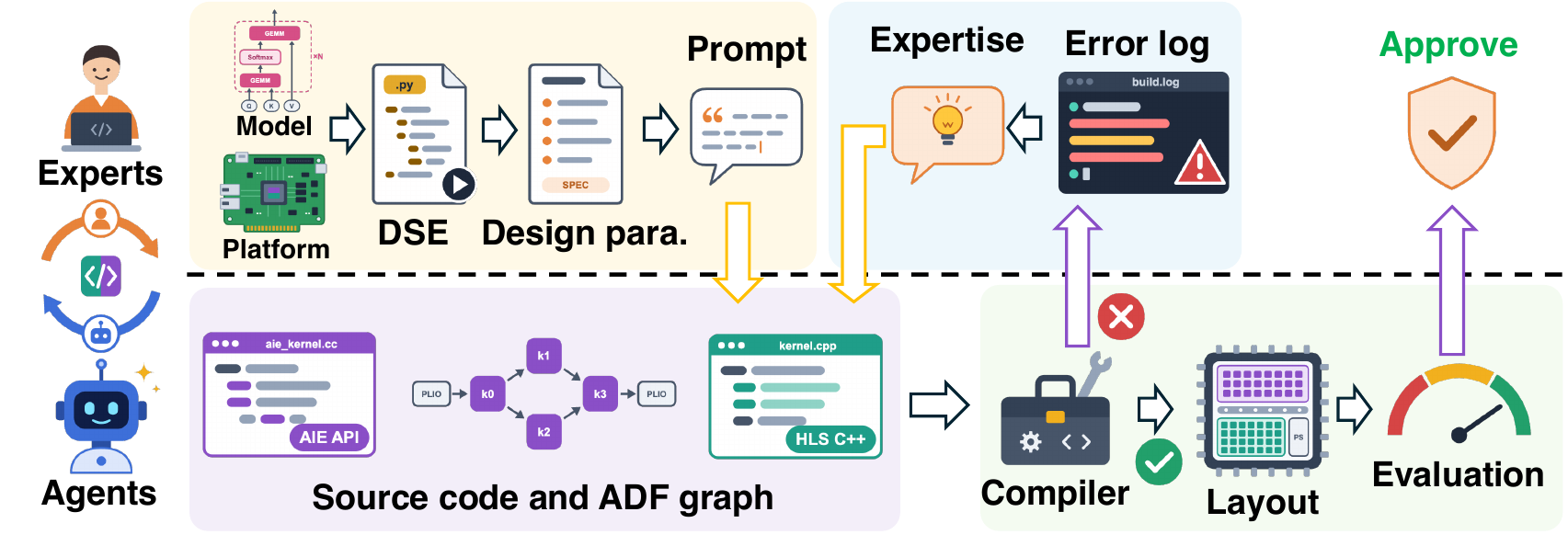}
  \vspace{-10pt}
  \caption{ATLAS workflow for end-to-end implementation on ACAP VEK280.}
  \vspace{-10pt}
  \label{fig:end2end_workflow}
\end{figure}

As shown in Figure~\ref{fig:end2end_workflow}, human experts first analyze the application graph with respect to the target platform and build an analytical model that estimates resource usage and performance. In our case study, we write a Python script that exhaustively searches the design space. The search covers the tile sizes in PL memory, AIE shared memory, and AIE local memory, as well as the DSP usage of the softmax and LayerNorm operators in the PL fabric. Using the analytical model, the script finds the optimal design point and converts its design parameters into a natural-language prompt that is given as input to the ATLAS agents.
ATLAS first retrieves the relevant documentation and programming skills to initialize the individual AIE kernels and the graph connections of the AIE fabric. It then compiles the AIE code and checks its functionality and performance in the vendor-provided AIE simulator (AIESIM). At this human-in-the-loop step, human experts review the test results and, when needed, give a checklist of required changes. After human approval, ATLAS moves on to the PL fabric: it writes the HLS code and, to save time, first checks functionality and performance at a small problem size. ATLAS then calls the backend tools to compile the design and run hardware emulation, and produces a working hardware design for human approval. If ATLAS cannot find a feasible solution within a preset number of iterations, it reports to the human experts, who can then add their domain knowledge to improve the hardware design.

In this design, we map the six MatMul operators onto the AIE array and insert the transpose, softmax, LayerNorm, and post-LayerNorm operators between them, all of which are executed in the PL.
The result is a pipelined design that forwards intermediate activations directly on-chip, which avoids extra off-chip memory accesses. This on-chip forwarding scheme is similar to the one in SSR~\cite{zhuang2024ssr}. However, SSR's source code cannot be reused directly: SSR targets the VCK190, which uses the first-generation AIE architecture, and that architecture differs significantly from the AIE-ML architecture of the VEK280. On-board testing shows that the design reaches a throughput of about 10.7 TFLOPS using 120 AIE tiles on the VEK280, and the whole end-to-end hardware design was completed in about 18 hours. A human expert would previously have needed several weeks to implement such a design, whereas ATLAS completes it within one day and still achieves relatively high throughput.

\section{Discussion}
\label{sec: discussion}
\noindent\textbf{The complexity in algorithm search:} The single-kernel optimization results in ATLAS present uncertainty, which is mainly due to the complexity of the design space combining multiple optimization and estimation techniques.
Currently, there are no mature DSE methods to holistically optimize the vectorization on a broad range of kernels and apply different optimization techniques as shown in Section~\ref{sec: gelu_case_study}.
ATLAS serves as a strong heuristic solution for optimizing different kernels, and we leave a more comprehensive or robust DSE method for future work.
\\
\noindent\textbf{Performance metric for the operators:} We choose the performance metric of the gap between the first token entering the PLIO and the last token leaving PLIO, as it gives a straightforward objective for the agent to optimize, represents all operations that happen in the AIE array, and thus avoids reward hacking.
The actual `performance' of a generated operator relies largely on the intended dataflow and execution pattern at the higher level.
The chosen first-in-to-last-out latency could be good for latency-critical cases, whereas when tiling is used at the PL level, the throughput could be a better metric. 
In this case, the manual reference designs with more stages and lower latency per stage could outperform the existing latency-optimized design generated by ATLAS.
With extensions on more skills and tools to extract the metrics, ATLAS can also support optimizing throughput.
\\
\noindent\textbf{The uncertainty in evaluation:}
The existing evaluation flow uses randomly generated test cases; thus, it is possible that some corner cases are not tested.
Still, with multiple iterations and independent tests after generation, most of the conventional cases are covered. 
We recognize the importance of test input vector coverage, and we architect ATLAS so that users can also provide their own test vectors while still leveraging the ATLAS framework to generate code whose numerical outputs are within a specified error tolerance compared with reference outputs.
We propose to explore methods for generating test vectors with broader coverage in future work, which may include using more random cases, applying agent-generated test cases, or integrating formal verification tools.
\\
\noindent\textbf{Towards agentic generation for spatial-accelerated large-scale applications}
Currently, the spatial acceleration works on ACAP~\cite{zhuang2024ssr,dong2024eq,danopoulos2026aie4ml,ji2026mu} applies a static partition strategy such that the AIE graph stays unchanged during runtime, with all kinds of accelerators pre-allocated on it.
For larger designs like the LLM prefill and decoding, graph reprogramming similar to IRON or chaining multiple boards is needed.
ATLAS can already generate different static operators, and can fuse operators or connect different operators on-chip with expert guidance.
We leave the discussion of graph reprogramming or multi-board collaboration for future work.
\\
\noindent\textbf{Migration between Ryzen AI and Vitis toolchains}
The Ryzen AI and Vitis toolchains have distinct programming interfaces. 
Still, migrating designs manually is viable, as demonstrated in Section~\ref{sec: reference_design}. 
Automatic migration is also possible.
First, both architectures generate the ELF and control code binaries; reusing them on a different target is possible with more exploration.
Second, an agent could follow the process of ATLAS dataset creation to learn from a design in Ryzen AI and reorganize a design in Versal, or vice versa.

\section{Conclusion}
We present ATLAS, an agentic toolchain and dataset for AI Engine compilation, optimization, and composition.
The key contributions of ATLAS include the ATLAS dataset with reference design and reference tests, and the ATLAS framework with the structured workflow and domain-specific skills.
With GPT-6 Astra, while a vanilla workflow struggles to generate correct designs, ATLAS achieves 100\% correctness on the dataset, and \texttt{ATLAS-WS}, with skills, achieves $8.17\times$ and $2.21\times$ speedups over the manual designs at the single-tile and operator levels, respectively.
For future work, additional algorithm search methodology, more performance metrics and evaluation methods, and increased automation in application-level generation can be explored.

\bibliographystyle{unsrt}
\balance
\bibliography{reference}

\end{document}